# Effect of high strain-rate on the microstructure and microhardness of metastable austenitic steel 321: A case of the Taylor impact test

N.V. Melekhin, N.N. Berendeev, V.V. Balandin, A.M. Bragov, D.A. Zotov, A.V. Nokhrin[(*)], D.D. Kulagin, K.A. Rubtsova

*Lobachevsky State University of Nizhniy Novgorod, 603022, Russia, Nizhny Novgorod*

nokhrin@nifti.unn.ru

**Abstract**

The microstructure and microhardness of austenitic steel 321 were studied after Taylor impact testing at velocities of 120, 165, 230, and 245 m/s. High-strain-rate (HSR) deformation was found to induce deformation twins in austenite grains, martensite formation, and refinement of $\delta$-ferrite particles. Strain-induced martensite formed at all tested velocities (120-245 m/s), whereas shear bands are observed only at the highest test velocity of 245 m/s. HSR deformation by Taylor impact test increased the microhardness in the impact zone. The microhardness of the steel in this zone reached 3780-3800 MPa and was comparable to that of ultrafine-grained steel. With increasing distance from the impact zone, the microhardness varied in a non-monotonic manner, indicating the occurrence of dynamic recrystallization. The effect of annealing temperature on the microhardness and microstructure of the steel was also investigated. Annealing at 600 and 700°C did not lead to significant changes in the microstructure, whereas increasing the annealing temperature to 800°C initiated recrystallization in all samples. Upon heating to 800°C, pronounced softening of the deformed steel was observed in the impact zone. After recrystallization annealing, the steel tested at a velocity of 245 m/s exhibited the in the minimum microhardness in the impact zone. It was shown that, at high strain rates, plastic deformation was localized predominantly near the impact zone, whereas at low strain rates, strain hardening occurred more uniformly throughout the sample volume. The temperature increase of the sample during impact at 245 m/s did not exceed 200°C, while the local strain in the impact zone reached 70%. The parameters of the Johnson-Cook (JC) constitutive model were determined using a combined experimental and computational approach. The simulation results were compared with the measured microhardness distributions in the samples. The JC model parameters obtained from Taylor impact testing were compared with those previously determined using the split Hopkinson pressure bar (Kolsky bar) technique.

**Keywords**: austenitic steel, Taylor impact test, microhardness, microstructure, Johnson-Cook model.

[(*)] Corresponding author (nokhrin@nifti.unn.ru)

# 1. Introduction

In recent years, the deformation behavior of structural metallic materials under high-strain-rate (HSR) impact conditions has attracted significant research interest. This interest is due to the anomalous deformation behavior of certain metallic materials [1-3], the non-conventional deformation mechanisms activated under such testing conditions [1, 2, 4-8], the specific features of structural-phase transformations in materials at HSRs [8–11], and the pronounced influence of prior thermo-mechanical treatment and fine-grained microstructures on their dynamic strength characteristics [11–16]. While significant attention has been devoted to studying HSR deformation in novel metallic materials (see, for example, [17–19]), the underlying deformation mechanisms in materials undergoing strain-induced phase transformations remain insufficiently understood.

The present study focuses on metastable austenitic steel 321, in which quasi-static plastic deformation at room temperature (RT) to a strain exceeding 5–10% leads to martensite formation [20, 21]. While the formation of martensite enhances the strength of the steel, it simultaneously reduces its corrosion resistance [22, 23]. Consequently, deformed austenitic steel is often subjected to high-temperature annealing, which promotes the reverse transformation of martensite to austenite and facilitates partial refinement of the coarse-grained austenitic structure [21, 24]. Currently, the effects of strain level and deformation temperature on the formation of strain-induced martensite are well studied [21]. It is well established that an increase in applied strain leads to an exponential rise in martensite content, whereas a decrease in deformation temperature results in a higher volume fraction of martensite [20, 21]. This phenomenon, coupled with the reverse transformation of martensite to austenite upon heating, forms the basis of modern processing routes for producing nanostructured and ultrafine-grained (UFG) austenitic steels with a unique combination of high strength and ductility [25, 26]. It should be noted that during HSR loading, a highly fragmented and UFG microstructure forms in metals and alloys [27–30], which should result in increased hardness and quasi-static strength at low loading rates. Grain refinement enhances strength at high loading rates; however, UFG metals do not always exhibit the expected increase in dynamic strength [31–37]. Some authors have reported that a small austenite grain size can suppress martensitic transformation [38], whereas others have obtained contradictory results [39-41] or emphasized the need to consider the bimodal microstructure formed [42, 43] during deformation and annealing. In a recent study [44] showed that the formation of martensite in UFG metastable austenitic steels is strongly affected by the specific severe plastic deformation method and processing conditions employed. This result is consistent with both classical and recent findings on the effect of stress state on the kinetics of martensitic transformation [45–47].

To date, the strengthening of ferritic, austenitic, and martensitic steels at HSRs has been extensively studied (see, for example, [48–56]). The results of dynamic testing of metastable steels indicate that very high energy-absorption capacity can be achieved through strain-induced phase transformations, including TRIP and TWIP effects [57]. Therefore, studying the features of phase transformations in metastable steels under HSR loading is of considerable scientific and practical importance.

The effect of HSR on martensite formation in metastable austenitic steels has been studied to a much lesser extent. The main challenge is methodological: it is necessary to correctly separate the effects of the test strain rate and self-heating of the metallic sample during HSR loading [58], the stress–strain state [46], and the localization of plastic deformation [59]. The authors of [21] highlight the conflicting influence of strain rate on the $\gamma \rightarrow \alpha'$ phase transition in these steels. It is generally assumed that an increase in strain rate leads to a decrease in martensite content [21], but the reported data are highly contradictory due to the influence of confounding factors on the $\gamma \rightarrow \alpha'$ phase transformation process. It is well known that during HSR deformation, heating of the rod surface can suppress the $\gamma \rightarrow \alpha'$ phase transformation [60-62], thereby facilitating the formation of a homogeneous UFG austenitic structure. Notably, high strain rates and plastic strain localization can promote the formation of finer martensite grains [63], which subsequently yields a finer-grained austenitic structure upon heating. Furthermore, localized deformation bands, which are characteristic of FCC metals, exhibit an elevated martensite content [63-67], thereby enabling the effective formation of various heterogeneous structures in these steels. At the same time, some metastable austenitic steels, such as AISI 321, may exhibit a high tendency to form Lüders bands even at low strain rates [68]. Summarizing the results of earlier studies [69-77], the authors of [68] noted the contradictory and paradoxical effect of the UFG microstructure and austenite stability, which depend on the preliminary thermomechanical treatment, on the formation and propagation of Lüders bands in metastable austenitic steels.

It is important to note that understanding the structural-phase transformations in metastable austenitic steels under HSR conditions is of significant practical importance for advancing Rotary Swaging (RS) technology [23-26]. RS is a highly effective technique to produce long rods with an UFG structure and enhanced mechanical properties. The fundamental principle of this process involves the HSR plastic deformation of a metal rod's surface through the repeated impact of high-strength forging hammers [78]. To increase the volume fraction of martensite in metastable austenitic steel rods, forced cooling [79] or specialized stepwise processing regimes during RS are often used [80].

One of the key characteristics of heterostructured austenitic steel samples obtained by RS is the non-uniform microhardness distribution across the rod cross-section [23, 25, 26, 79]. As demonstrated in [79], at high strain levels, the maximum hardness values are reached at both the center and the surface of the RS-processed rod cross-section, whereas a decrease in hardness is observed at a distance of ~1–2 mm from the surface. Heterostructured austenitic steels produced by RS exhibit a combined with an excellent balance of high strength, good ductility, corrosion resistance, impact toughness, and cyclic durability [25, 26]. Therefore, studying the microstructural evolution and mechanical properties of metastable austenitic steels under HSR conditions represents an important practical objective.

One of the most established techniques for studying the plastic flow of metals and alloys under HSR conditions is the Taylor impact test [81, 82]. This method is based on the high-rate impact of a sample against a high-strength target. While the primary advantage of the Taylor impact test is the experimental simplicity, a significant limitation is the complexity involved in interpreting the results, which requires advanced computational modeling of material deformation behavior and the calculation of stress-strain distributions within the impacted samples. The effectiveness of this test in analyzing microstructural evolution under HSR conditions has been previously demonstrated for various structural materials in numerous studies [83–86]. However, the evolution of the phase composition in metastable austenitic steel 321 during HSR Taylor impact testing remains unexplored.

The study aims to investigate the microstructural evolution and microhardness variations in metastable austenitic steel 321 during Taylor impact testing and subsequent annealing. This study focuses on the effect of the initial impact velocity on the phase composition, grain microstructure parameters, and microhardness of stainless steel 321.

## 2. Materials and methods

The object of study is steel 321 in the as-received hot-deformed state. Cylindrical samples, 5 mm in diameter and 25 mm in length, were machined from the central region of 20 mm diameter rods using electrical discharge machining and subjected to Taylor impact testing. The tests were conducted at RT using a 20 mm caliber gas gun. The samples impacted a steel target with a hardness of 52 HRC at initial velocities of 120, 165, 230, and 245 m/s. At high test velocities, the impact angle between the sample and the target was ~86–87°. As an example, Fig. 1 shows the impact of a steel sample on a target at initial velocities of 120 and 245 m/s.

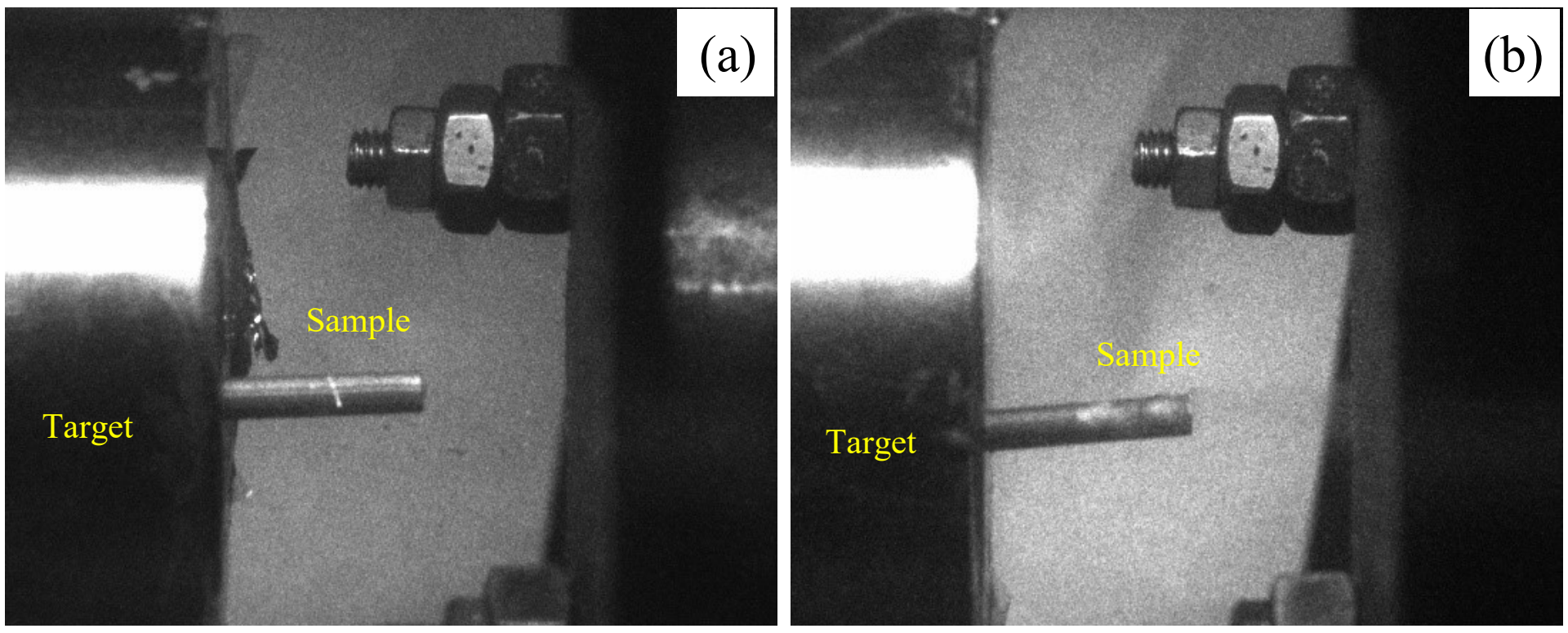

**Fig. 1.** Photographs of the impact of a steel sample on a target at initial velocities of 120 m/s (a) and 245 m/s (b)

After testing, the samples were sectioned along their axis by electrical discharge machining (EDM). Sectioning was performed in distilled water to prevent sample heating. The regions examined for microstructure and microhardness are labeled *A*, *B*, *C*, *D*, and *E* in Fig. 2. Region *D* was located ~2–2.5 mm from the impact zone, while region *E* was located ~10–11 mm from the impact zone. Regions *A*, *B*, and *C* were assumed to characterize the material condition in the impact zone, whereas region *F* corresponded to undeformed metal. The location of region *D* was selected on the basis of hardness measurements: as will be shown below, a local decrease in microhardness is observed in this region.

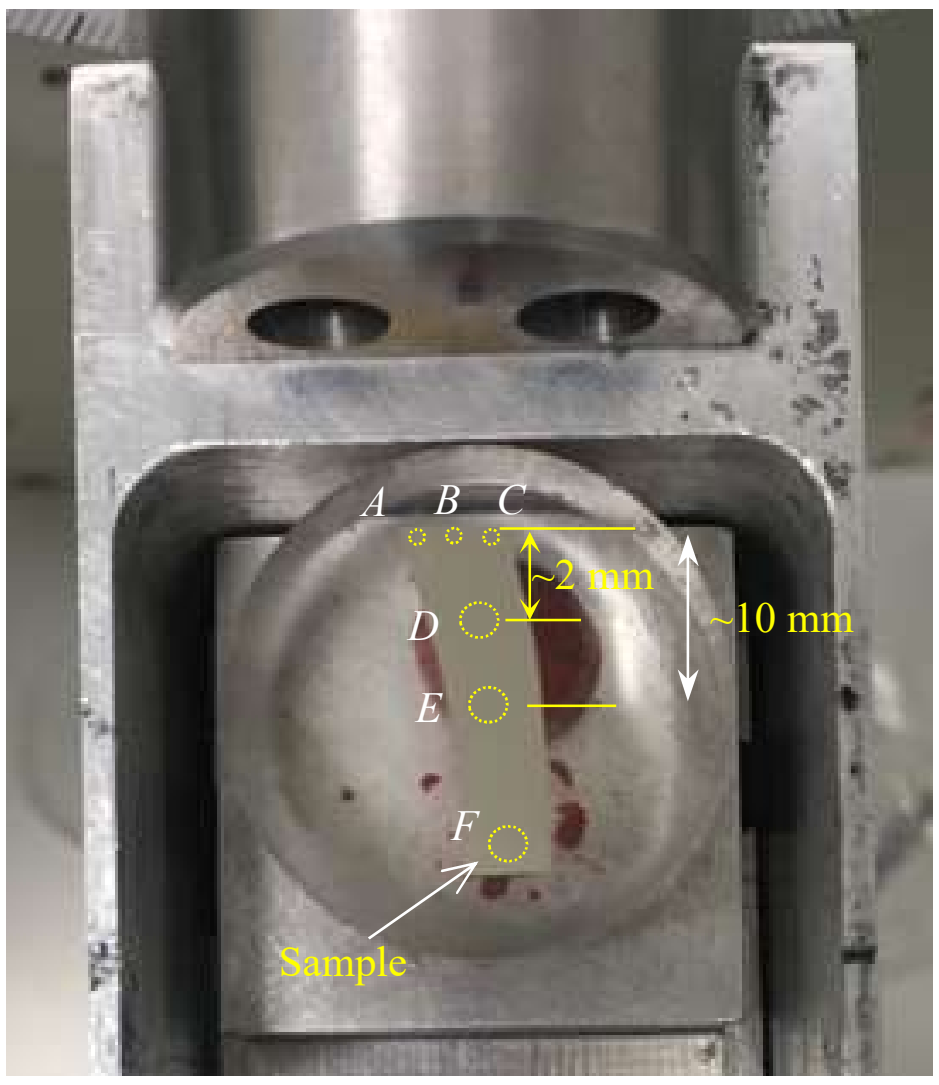

**Fig. 2.** Sample tested at 245 m/s, mounted in an aluminum holder for X-ray examination. The regions examined for microstructure and microhardness are outlined by yellow dashed lines

Microhardness (*HV*) measurements were performed using a Qness A60+ tester under a load of 300 g and a dwell time of 15 s. Measurements were taken along the axis of the samples after the test. For the study, the samples were sectioned along their central axis, mounted in bakelite, and polished to a final surface roughness of 1 μm. Microhardness mapping was conducted across the sample cross-section with a step size of 350 μm to obtain the two-dimensional microhardness distribution.

Microstructural characterization was performed using a JEOL JSM-6490 scanning electron microscope (SEM). These studies were conducted on the same metallographic cross-sections used for microhardness mapping. For crystallographic contrast imaging, the metallographic surfaces were electropolished in a solution of $CH_3COOH$ + 10% $HClO_4$ for 20 s ($U$ = 30 V, $I$ = 3 A). For SE imaging, the electropolished surfaces were subsequently subjected to electrolytic etching in a 10% alcoholic solution of $HNO_3$ ($U$ = 3 V, $I$ = 0.3 A). EBSD analysis was performed on a Tescan Vega 2 SEM equipped with an Oxford Instruments Nordlys 2 EBSD detector. EBSD mapping of a 100×100 μm area was performed by acquiring Kikuchi diffraction patterns at each point, followed by post-processing of the data using the EMSoft software package. The EBSD maps were reconstructed using MTEX software. Metallography was conducted using a Leica IM DRM optical microscope.

Annealing of the deformed samples was performed in an EKPS-10 air furnace. Prior to annealing, the furnace and the steel plate were preheated for 1.5 h at the target annealing temperature. Annealing at 600, 700, and 800 °C was conducted for 30 min after the samples had reached thermal equilibrium (the average heating time for a sample on the steel plate was ~1 min).

X-ray diffraction analysis (XRD) was carried out on a Haoyuan DX-2700BH diffractometer with cobalt $K_{\alpha}/K_{\beta}$ radiation ($\lambda_{CoK\alpha} = 0.1791$ nm and $\lambda_{CoK\beta} = 0.1621$ nm, respectively) with divergence and scatter slits set to 1° (DS = SS = 1°), a step size of 0.04°, and a counting time of 3 s per step. X-ray measurements were performed with the sample mounted in an aluminum holder (Fig. 2). The slit in front of the detector was 0.15 mm wide. To analyze the deformed region, the sample was positioned so that the X-ray beam irradiated the quarter of the sample that experienced the greatest deformation during impact. In Fig. 2, the location of this region is defined by the distance from zones *A*, *B*, and *C* to zone *D*. The metallographically prepared cross-sections were used for the XRD measurements. Qualitative analysis was performed using Bruker DIFFRAC.EVA software and the Powder Diffraction File (PDF-2, 2012 release) database of the International Centre for Diffraction Data (ICDD).

Magnetic phase analysis (MFA) was performed using a MAG-51B ballistic magnetometer. The saturation magnetization was measured at RT and compared with a reference standard to evaluate phase transformations, specifically to identify strain-induced martensite.

Numerical modeling of the deformation behavior of the steel sample was performed using the finite element method (FEM) in ANSYS Workbench software. The material constants for the Johnson-Cook (JC) constitutive model were identified using a combined experimental-computational approach, following the methodology described in [51].

## 3. Results

### *As-received steel*

The average microhardness of the as-received steel was 1882 ± 80 MPa, exhibiting a uniform distribution across the entire sample cross-section. The material exhibited a homogeneous austenitic microstructure with an average grain size of 15 ± 3 μm (Fig. 3a). The microstructure contained large titanium nitride particles and elongated δ-ferrite particles. In cross-section, the δ-ferrite particles are up to 10–15 μm long (Fig. 3b), whereas in the longitudinal direction they reach 0.5–1 mm (Fig. 3c).

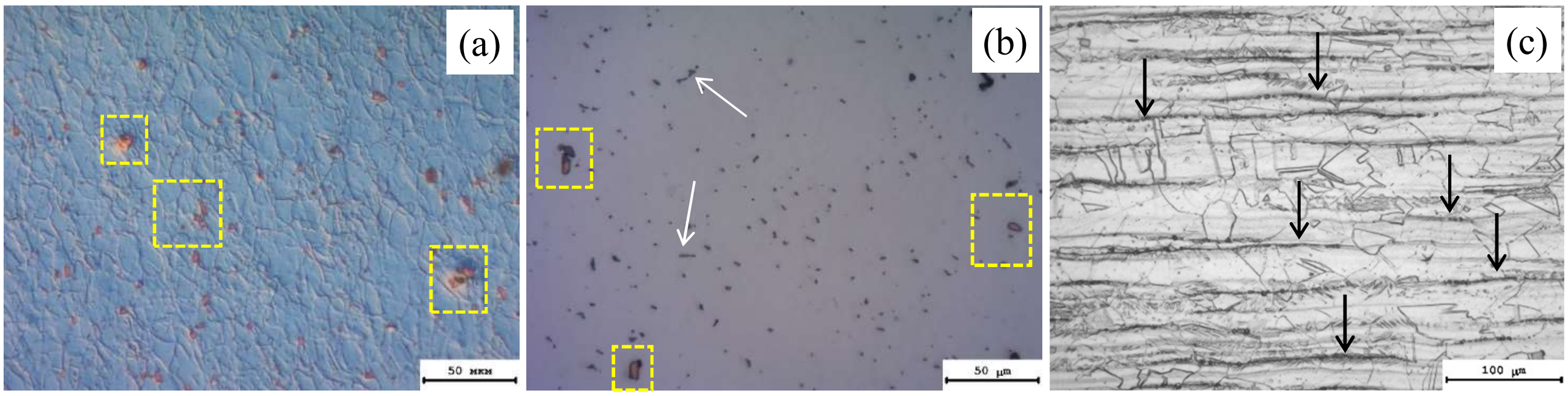

**Fig. 3** Microstructure of the as-received austenitic steel: (a) grain structure; (b) etched microstructure revealing δ-ferrite (indicated by white and black arrows) and titanium nitride (indicated by the yellow dashed line). Transverse (a, b) and longitudinal (c) sections of the samples. OM

Fig. 4 presents the XRD patterns of the as-received steel. The patterns reveal diffraction peaks corresponding to the primary austenite phase, γ-Fe (PDF 01-071-4407, ICSD 53449). The relative intensities of the γ-Fe peaks deviate from the theoretical value specified in the PDF 01-071-4407 reference card. This deviation indirectly indicates the presence of a preferred grain orientation, or crystallographic texture, in the material under investigation. No peaks corresponding to α-Fe (PDF 00-006-0696; ICSD 53802) or TiC were detected in the diffraction patterns of the coarse-grained steel.

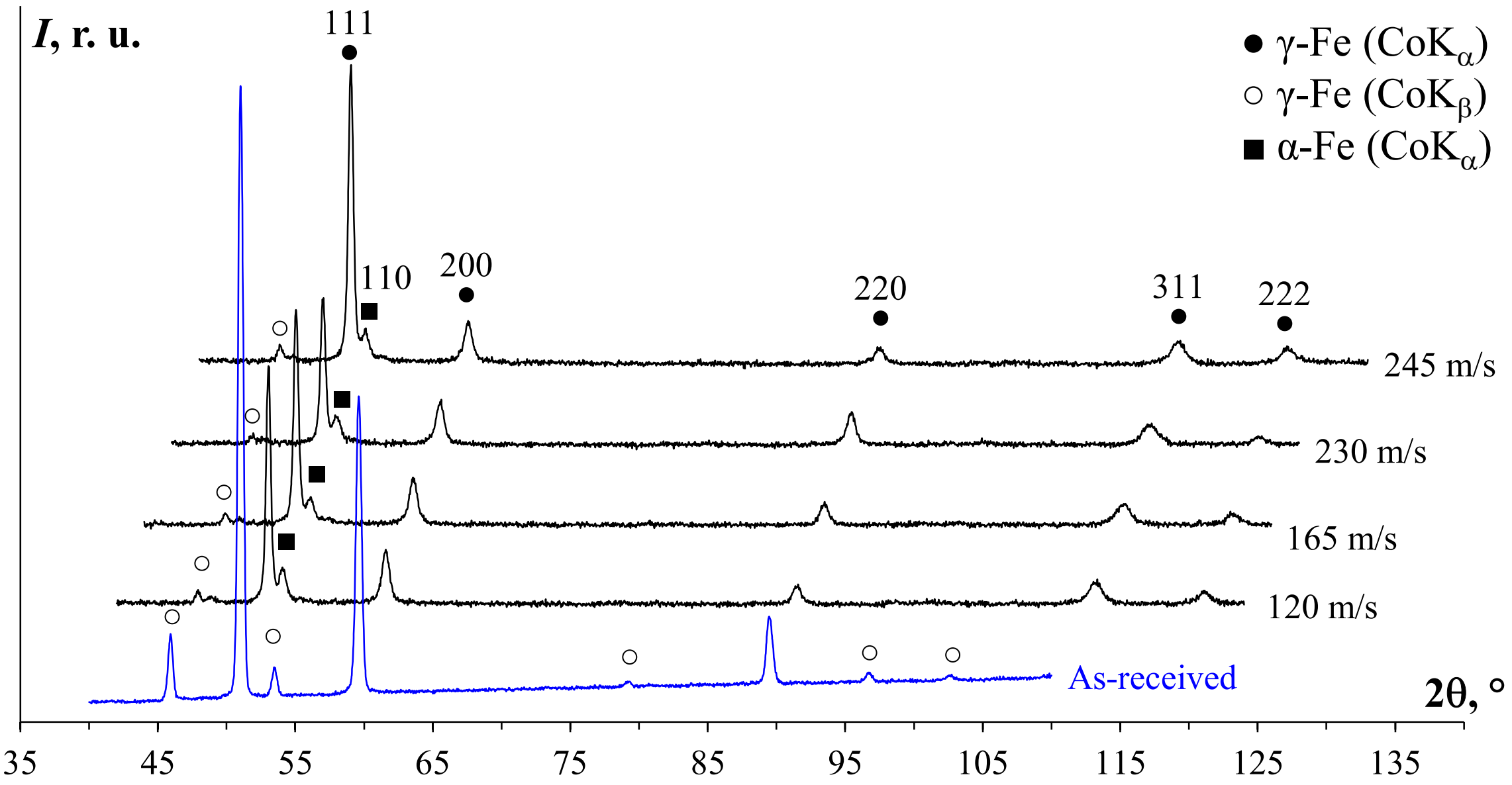

**Fig. 4** XRD patterns of the as-received steel and after impact testing at various velocities. The initial impact velocities are indicated next to the corresponding patterns

### *Steel after Taylor impact testing*

Taylor impact testing results in non-uniform plastic deformation of the samples. The most pronounced geometric changes are observed near the impact interface with the steel target (see Zones *A*, *B*, *C* in Fig. 2). Increasing the initial impact velocity of the samples leads to higher plastic strains near the impact zone. For example, Fig. 5 shows photographs of the samples after impacting with the target at the lowest (120 m/s) and highest (245 m/s) velocities. Visual inspection and metallographic examination revealed no microcracks in the impact zone. The asymmetric shape of the deformed samples (Fig. 5b) suggests that the sample axis deviated from the normal to the target surface during testing.

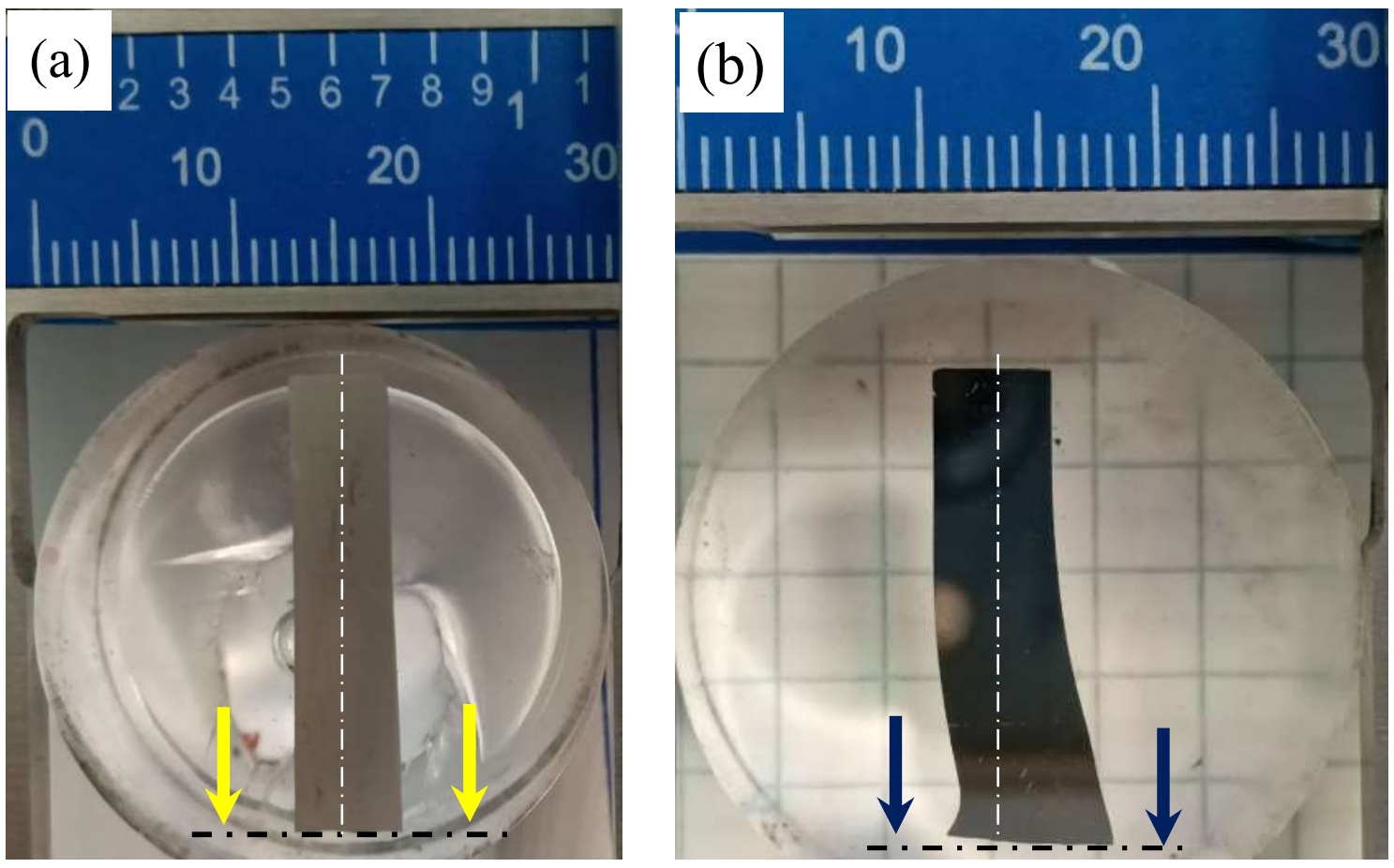

**Fig. 5** Photographs of the samples after impacting at 120 (a) and 245 m/s (b). The black dashed line marks the impact plane. The white dashed line indicates the axis of the sample along which the microhardness distribution was measured up to the impact plane (Fig. 7)

Away from the impact zone, the microhardness of the sample remains similar to that of the as-received steel. A characteristic microhardness profile in the deformed region of the sample is presented in Fig. 6. As seen in Fig. 6, near the impact zone formed at 120 m/s, the microhardness reaches 3600 MPa, which is nearly twice that of the undeformed material. As the distance from the impact zone increases, the microhardness decreases to 2500–2580 MPa at a distance of $x = 10$ mm. Increasing the impact velocity to 245 m/s leads to an increase in the microhardness to 3780–3800 MPa in the impact zone (area *A*, *B*, *C*) (Fig. 7), while at a distance of $x = 10$ mm (area *F*), it remains as high as 3100–3220 MPa. The achieved microhardness values (~3780–3800 MPa) are comparable to those measured in the core of ultrafine-grained 6 mm diameter 321 steel rods (total true strain $e = 91\%$) obtained by RS without forced cooling (~3960–3990 MPa) [23].

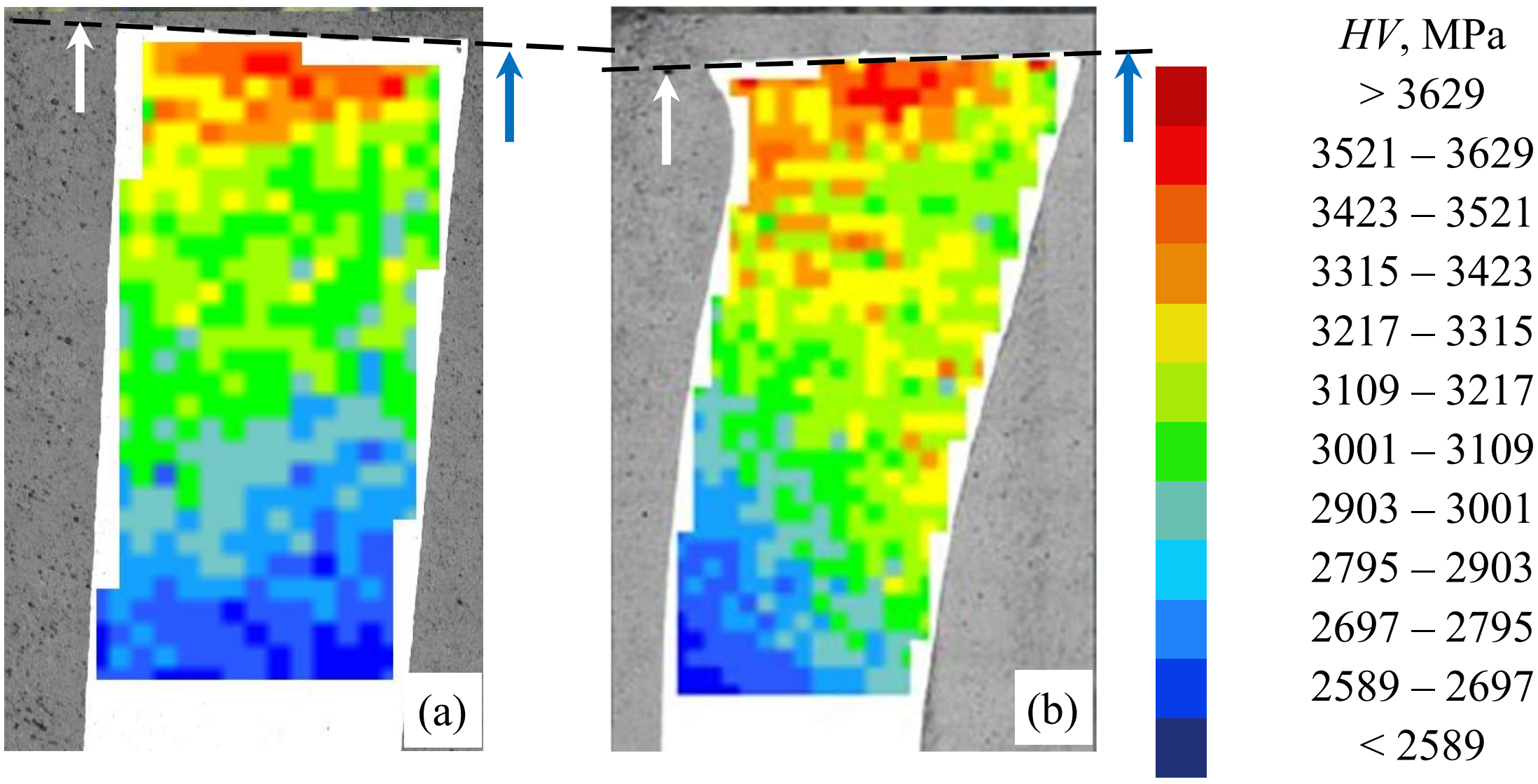

**Fig. 6** Microhardness distribution near the impact zone of the sample against the steel target following Taylor impact testing at 120 (a) and 245 m/s (b). The impact plane is marked by a dashed line

The core microhardness profile, $HV(x)$, as a function of distance from the impact plane, can be well approximated by a linear function for all samples (Fig. 7), with the coefficient of determination $R^2$ = 0.78-0.95. At the same time, at distances of $x$ ~1.5–2.5 mm from the impact zone, the microhardness drops below the linear trendline. For samples tested at 230 and 245 m/s, the magnitude of this local hardness reduction reaches 600–700 MPa, which is significantly greater than that observed for the samples tested at lower velocities (120 and 165 m/s). This non-monotonic behavior in the $HV(x)$ profiles for the samples tested at 230 and 245 m/s is further confirmed by the lower coefficient of determination ($R^2$ = 0.77–0.81). The slope of the $HV(x)$ linear fit remains consistent across all impact velocities, within the experimental margin of error (Fig. 7).

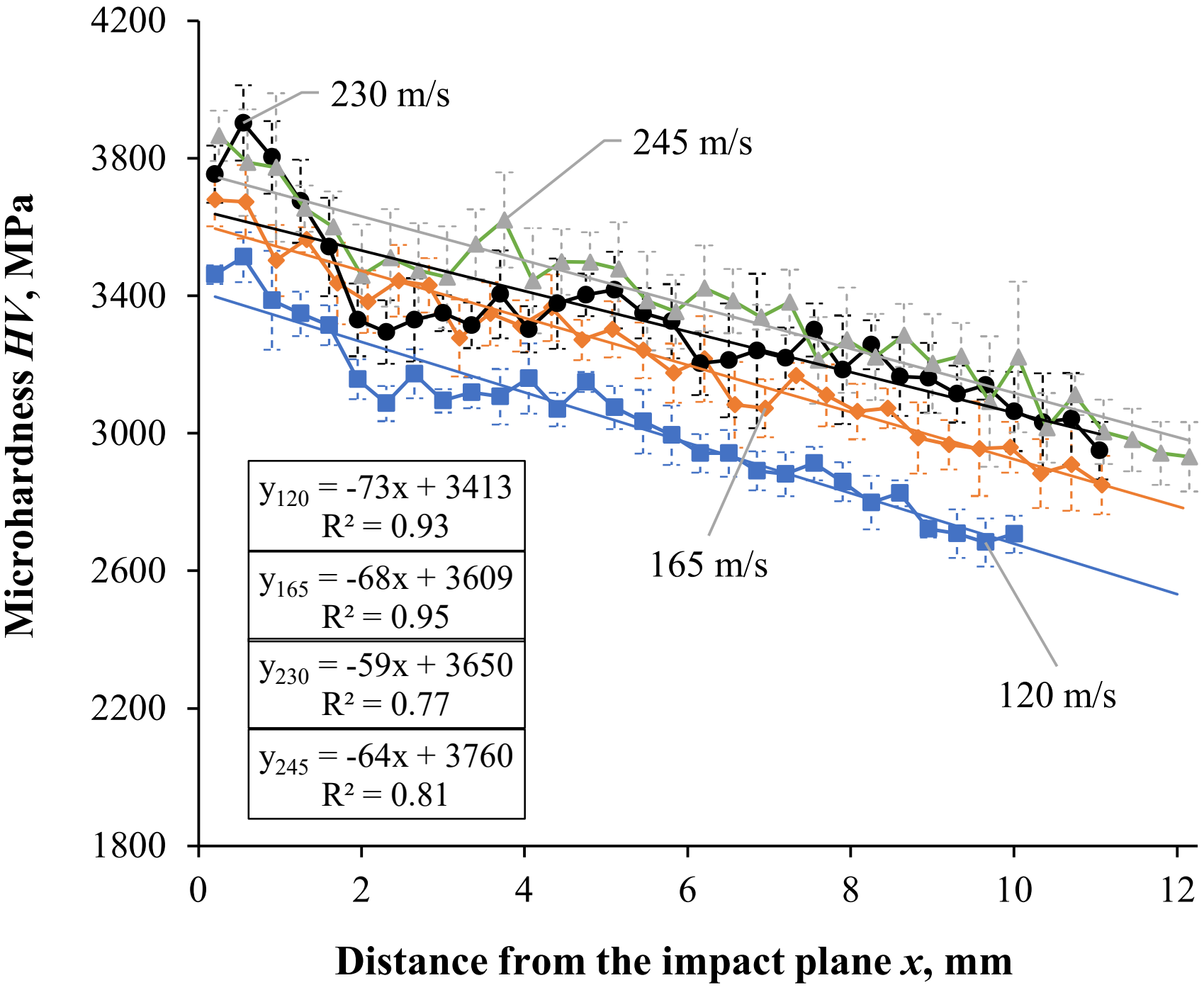

**Fig. 7** Microhardness profiles as a function of distance from the impact plane. Impact velocities are indicated in the figure. The measurement line is marked by the white dashed line in Fig. 3

As shown in Fig. 7, at a distance of 4–5 mm from the impact surface, the $HV(x)$ profile exhibits a characteristic non-monotonic behavior, with a minimum at $x$ = 2–2.5 mm. This region of reduced microhardness corresponds to region *D* in Fig. 2. With increasing distance from the impact zone, $HV$ increases relative to the expected linear decrease in hardness. Increasing the test velocity enlarges the extent of the microhardness decrease and, consequently, reduces the coefficient of determination for the linear correlation, $R^2$ (Fig. 7). This stepwise/non-monotonic variation in hardness, $HV(x)$, may indirectly indicate the occurrence of dynamic recrystallization during Taylor impact testing of the steel (see also [87-89]).

Prior to presenting the microstructural results, it should be noted that no intergranular microcracks were detected after Taylor impact testing over the entire velocity range of 120–245 m/s.

Previously, the authors of [86] reported the possibility of intergranular microcrack formation in a metastable austenitic steel under shock-wave loading at similar velocities.

The grain microstructure of the samples after testing contains an increased fraction of deformation twins. However, increasing the impact velocity from 120 to 245 m/s has no noticeable effect on the volume fraction of these twins. Instead, it alters the grain geometry: the shape of the austenite grains changes from equiaxed to elongated, in accordance with the direction of plastic flow of the material in the impact zone (Fig. 8a, b). The microstructure of the samples in the impact zone after testing at an impact velocity of 245 m/s is characterized by the presence of deformation twins (Fig. 8c,d), which, according to [20, 21, 63], can serve as potential sites for martensite formation.

Following impact testing at 245 m/s, macroscopic shear bands are observed to form in the near-surface region of the sample, propagating into the sample at an angle close to 45° (Fig. 9). The formation of such macroscopic shear bands is characteristic of high-strain-rate deformation [7, 62, 63] and is often observed during severe plastic deformation of metastable materials.

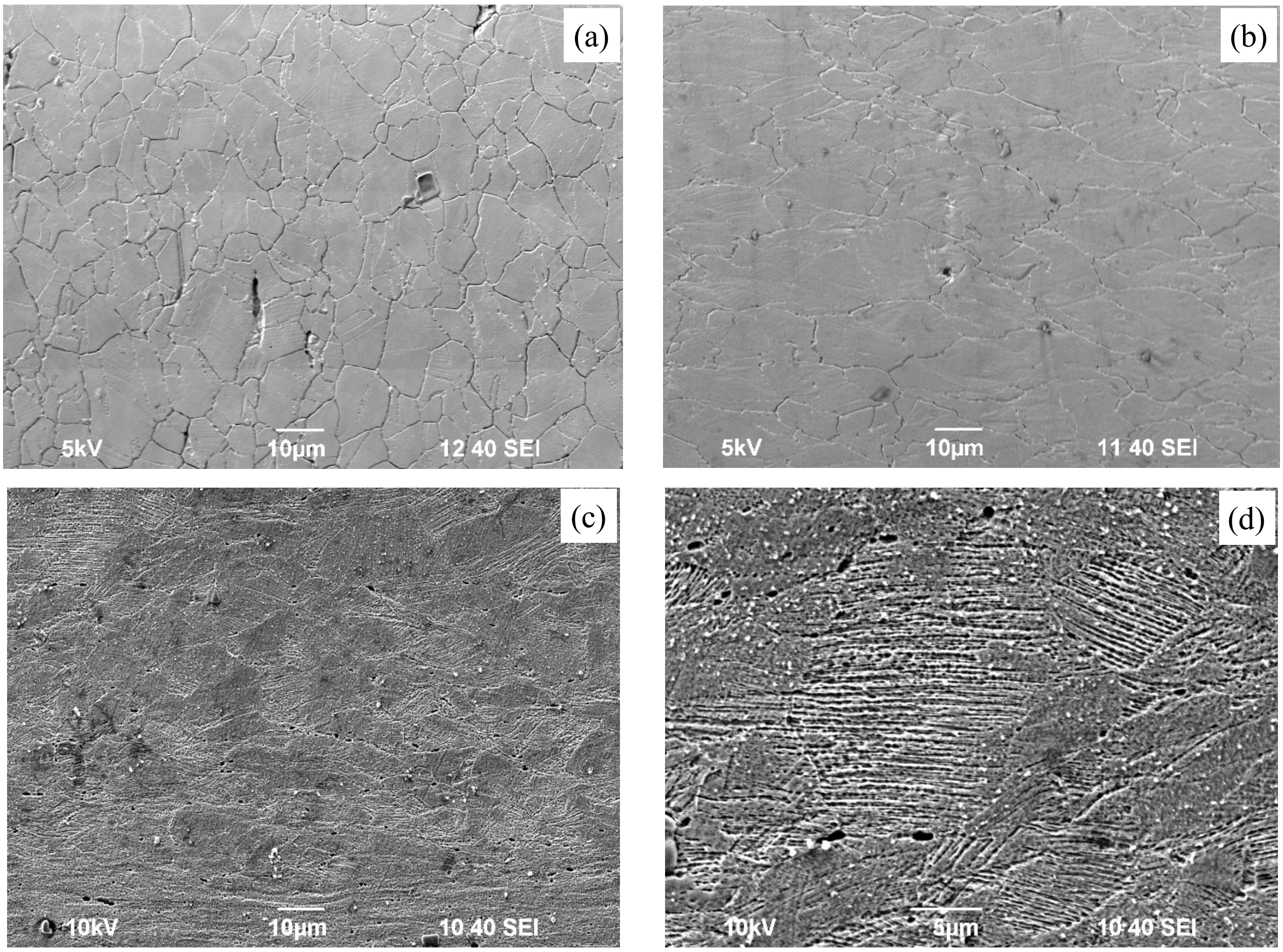

**Fig. 8** Microstructure of the steel samples near the impact surface (Zone *B*) after testing at 120 m/s (a) and 245 m/s (b, c, d). SEM

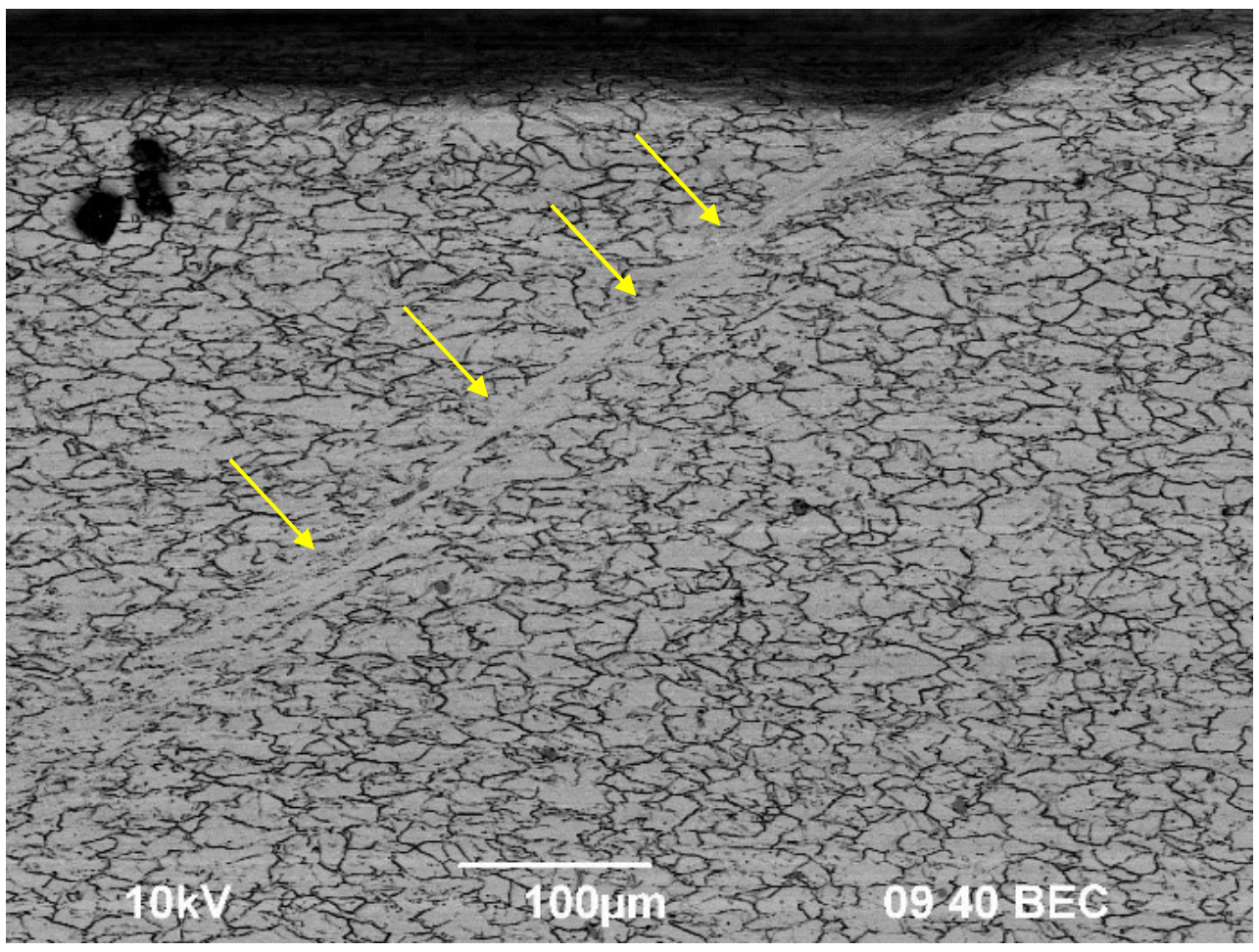

**Fig. 9** The formation of macroscopic shear bands in the near-surface region (Zone *B*) of the samples after test at 245 m/s. The shear band is marked with yellow arrows. SEM

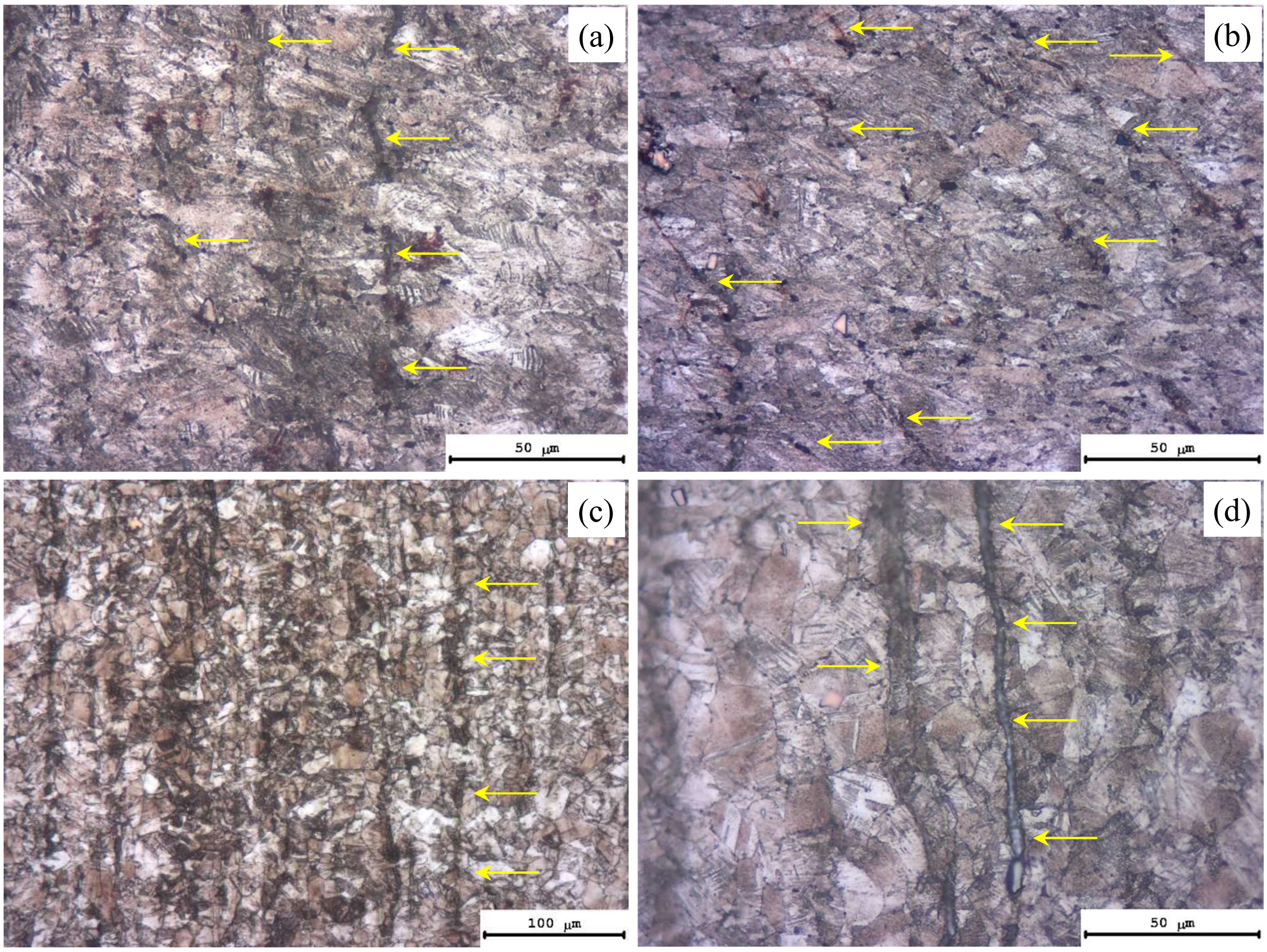

**Fig. 10.** OM images of δ-ferrite particles in zones *B* (a, b) and *D* (c, d) of samples tested at 230 m/s (a, c) and 245 m/s (b, d). Arrows indicate severely fragmented δ-ferrite particles

Metallographic studies reveal that significant fragmentation of the δ-ferrite particles occurs in the impact zone against the target, even when tested at the minimal impact velocity of 120 m/s. Near the impact zone, the δ-ferrite particles are so severely fragmented that they may no longer be resolvable by optical microscopy (Fig. 10a,b). Some highly fragmented δ-ferrite particles in Fig.

10a,b are marked by yellow dashed lines. With increasing distance from the impact zone, the degree of fragmentation of the δ-ferrite particles decreases, and the δ-ferrite bands in the central region of the sample again become clearly visible by optical microscopy. Such δ-ferrite particles in Fig. 10c,d are indicated by yellow arrows and dashed lines.

Analysis of the SEM images in Fig. 10c, d reveals that region *D* exhibits a multi-grained microstructure, which is characteristic of dynamic recrystallization (see [90]). In zone *B*, the number of such grains is very small, and their size is significantly smaller than in zone *D* (Fig. 10a, b). Local microhardness measurements under a 25 g load demonstrated a 15-20% reduction in hardness within the recrystallized regions compared to the surrounding unrecrystallized matrix.

Fig. 11 presents EBSD analysis results of the microstructure of the deformed samples. Instead, the microstructure consists of heavily deformed austenite grains containing deformation twins (Fig. 11). Furthermore, the grain boundary misorientation angle distributions obtained from EBSD indicate that the fraction of high-angle grain boundaries (HAGBs) remains virtually independent of the impact velocity, ranging from 44 to 48%.

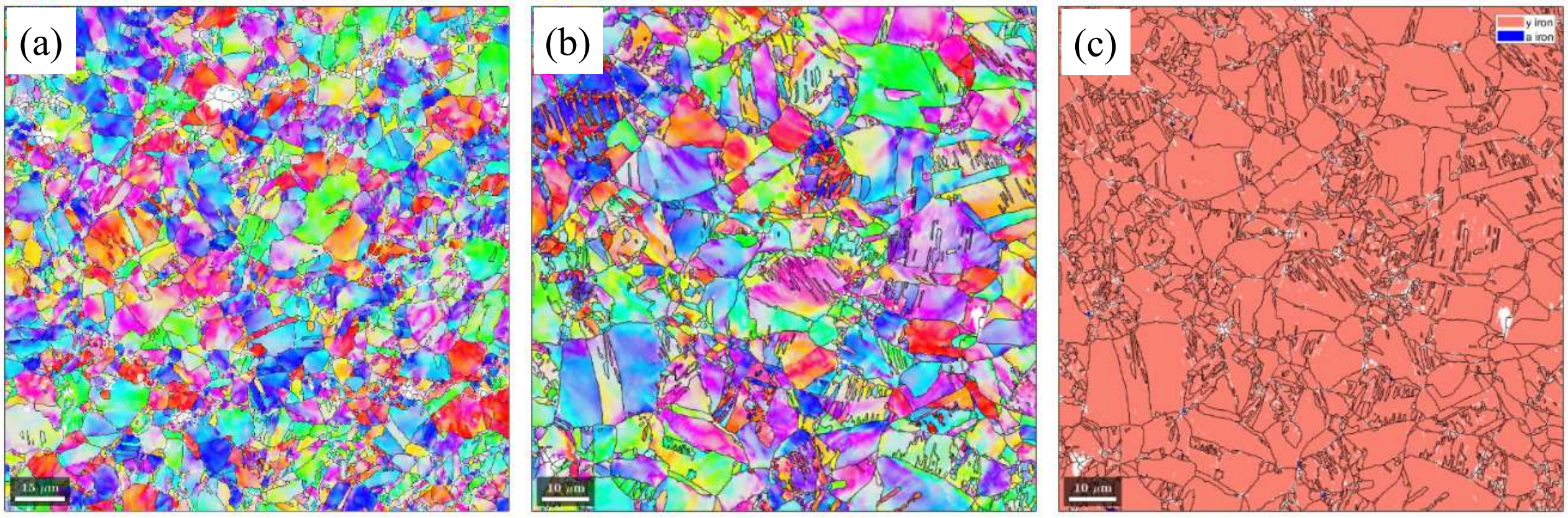

**Fig. 11** EBSD characterization of the deformed samples in the impact zone: (a, b) crystallographic orientation maps of the samples tested at 120 m/s (a) and 245 m/s (b); (c) phase map of the sample tested at 245 m/s

Fig. 4 presents the XRD patterns of the deformed regions of the samples. The analysis reveals that in all coarse-grained steel samples after Taylor impact testing, there is a γ-Fe phase with an increased lattice parameter (0.360 ± 0.001 nm), as well as an α-Fe phase (PDF 00-006-0696, ICSD 53802). Additionally, diffraction peaks from the $CoK_{\beta}$ radiation line are present for both phases across all patterns. Notably, the (110) α-Fe diffraction peak is absent in the as-received coarse-grained steel but presents in the XRD patterns of the samples following impact testing. This confirms that the (110) α-Fe peak is due to the formation of α'-martensite. Consequently, this finding demonstrates that martensite forms during the Taylor impact test even at the lowest impact velocity of 120 m/s. However, the intensity of this (110) α-Fe peak exhibits only a weak dependence on the impact velocity (Fig. 4). Furthermore, the absence of additional α-Fe diffraction peaks in combination with a pronounced crystallographic texture in the deformed samples makes it difficult to quantify the volume fraction of α'-martensite by X-ray method.

Analysis of the XRD patterns shows that the full width at half maximum (FWHM) of the austenite diffraction peaks remains virtually independent of the impact velocity in the undeformed central region of the sample. In contrast, within the deformed regions, the FWHM increases monotonically with increasing impact velocity (Fig. 12). The FWHM dependences on the impact velocity can be accurately approximated by linear regression, demonstrating a strong correlation ($R^2$ = 0.73-0.94). The lattice microstrains (ε) of the austenite phase were calculated using the Williamson-Hall method [91], yielding an average value of $\varepsilon \sim 2.3 \cdot 10^{-3}$ for an impact velocity of 245 m/s.

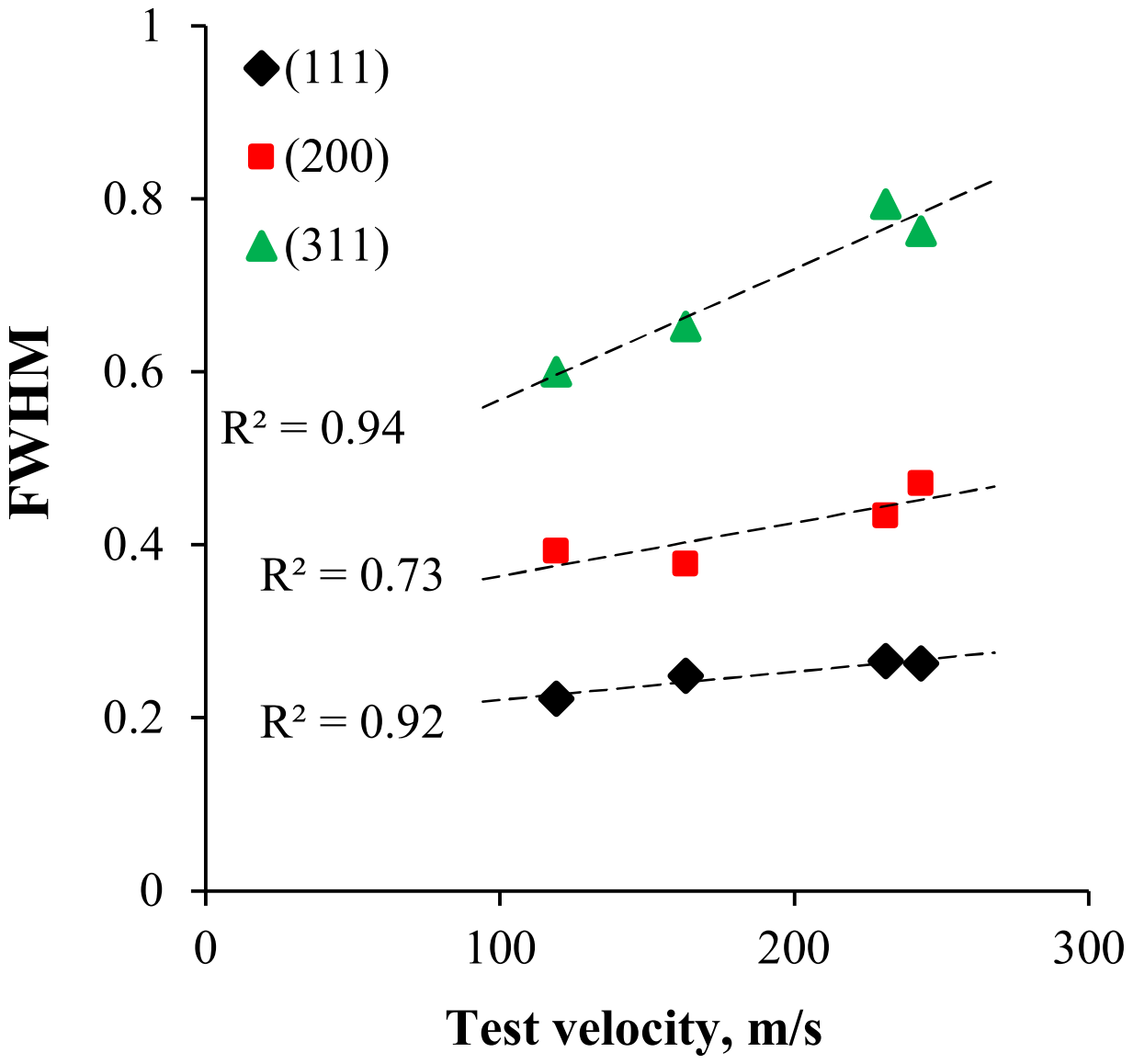

**Fig. 12.** Dependence of FWHM for different diffraction peaks of austenite on the test velocity

### *Effect of annealing on the microstructure and microhardness of the deformed steel*

Fig. 13 shows SEM images of the microstructure of Zone *B* after annealing at different temperatures. Annealing at temperatures up to 600°C does not lead to any noticeable microstructural change in the samples, regardless of the initial velocity (Fig. 13a, b). Increasing the annealing temperature to 700°C leads to the formation of recrystallized regions in the impact zone of the samples tested at 230 and 245 m/s (Fig. 13d). Upon annealing at 800°C, recrystallization occurs near the impact zone of all samples (Fig. 13e, f). The average austenite grain size slightly decreases from 5.3 ± 0.7 μm to 3.7 ± 0.4 μm with an increase in the impact velocity from 120 to 245 m/s.

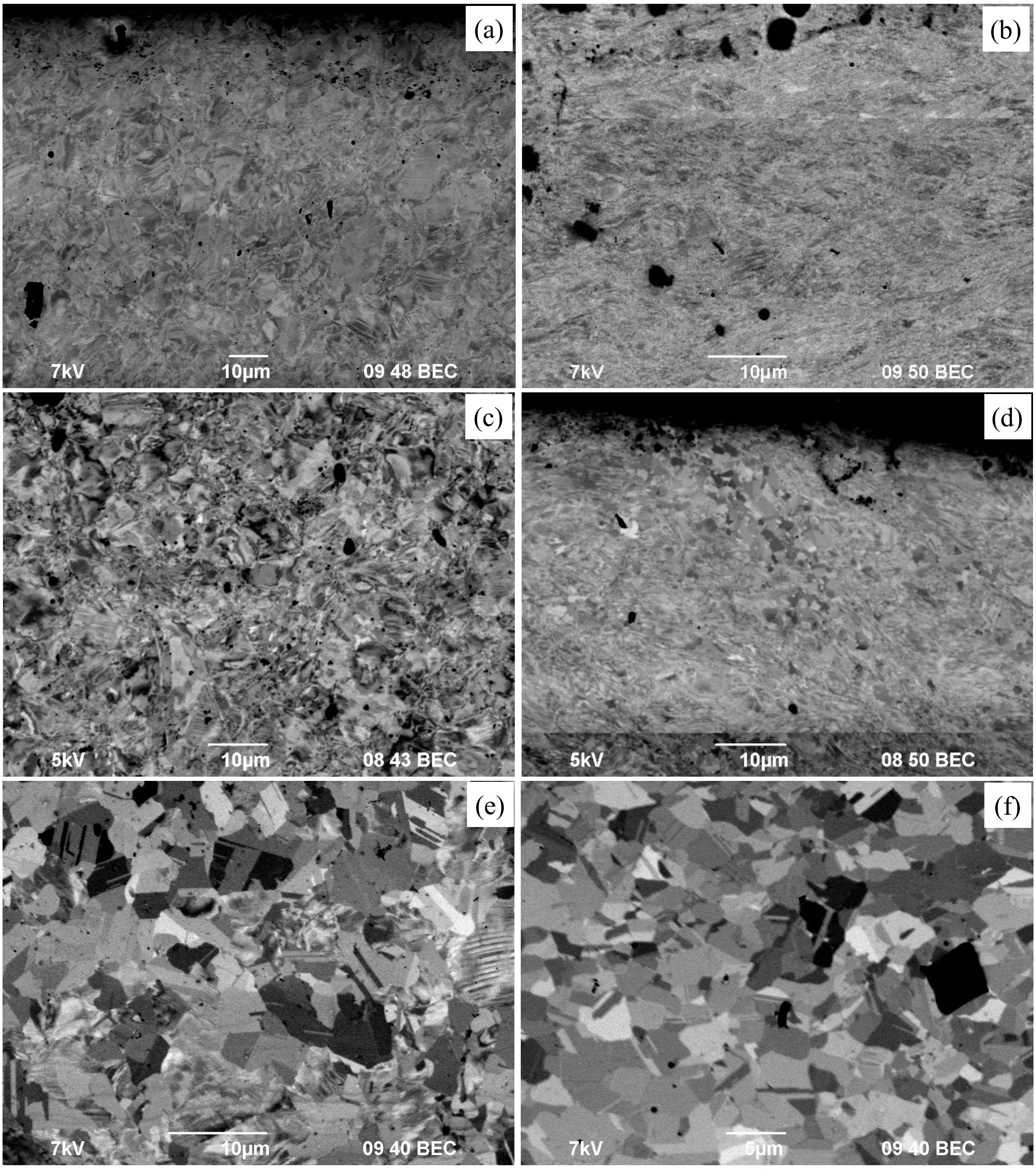

**Fig. 13** Microstructure of the impact zone (Zone *B*) of the samples tested at 120 m/s (a, c, e) and 245 m/s (b, d, f), and subsequently annealed at 600°C (a, b), 700°C (c, d), and 800°C (e, f). SEM

Attention should be paid to the unexpected behavior of the $HV(x)$ profiles for the annealed samples. As shown in Fig. 14, annealing at 600-700°C does not lead to any significant change in the overall shape of the $HV(x)$ profiles. With an increase in the annealing temperature to 800°C, a sharp decrease in the microhardness occurs near the impact plane (Fig. 14), which is attributed to the recrystallization processes described above. An increase in the impact velocity does not significantly change the microhardness of the recrystallized metal directly in the impact zone, but it has a significant effect on the overall $HV(x)$ profile. Specifically, Fig. 14 shows that the $HV(x)$ profiles become non-monotonic, exhibiting a distinct maximum. Moving away from the impact plane initially leads to an increase in the microhardness of the recrystallized sample. At a certain distance, $x_1$ from the impact plane, the microhardness of the annealed sample approaches that of the unannealed steel. With a further increase in $x$ ($x > x_1$), a gradual decrease in the microhardness is observed. This result suggests that the volume of the recrystallized region increases with increasing impact velocity.

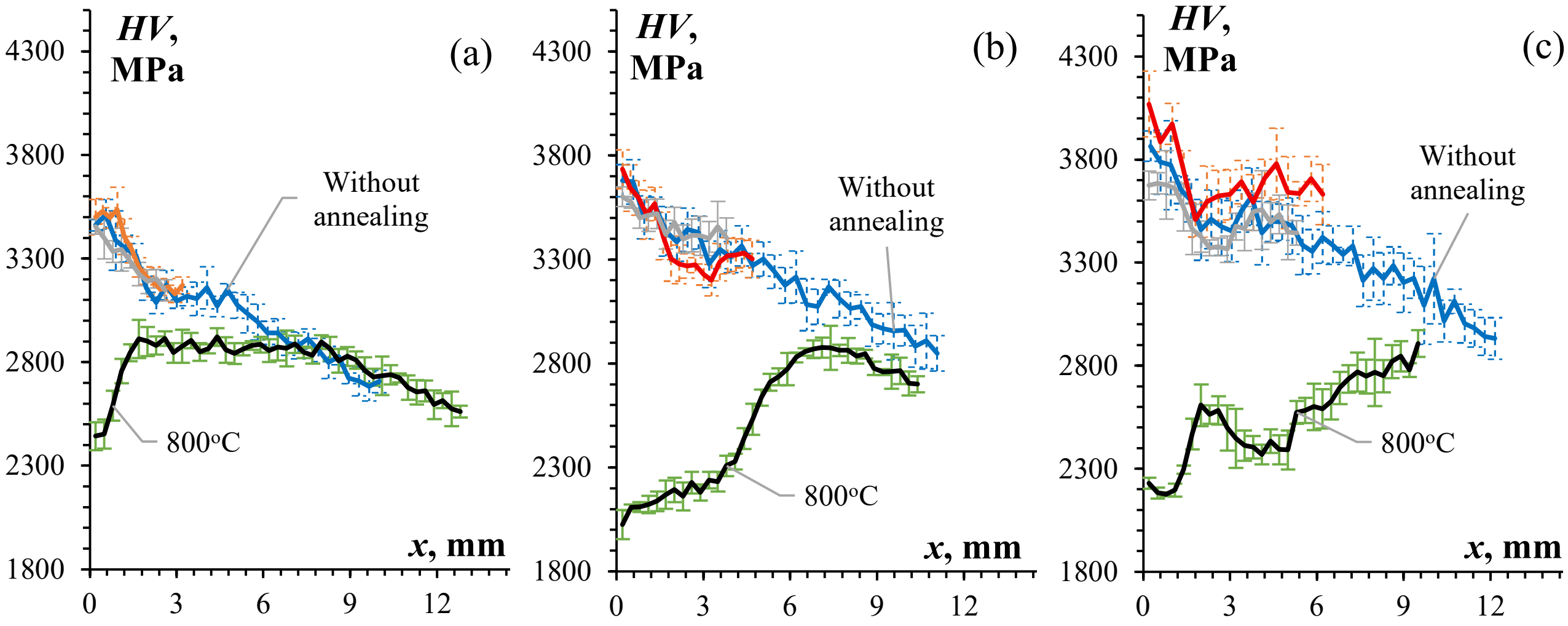

**Fig. 14** Microhardness profiles, $HV(x)$, in the annealed samples tested at 120 (a), 165 (b), and 245 m/s (c). Blue line: no annealing; red line: annealing at 600°C; gray line: annealing at 700°C; black line: annealing at 800°C. Specific annealing temperatures are also labeled directly on the plots

Furthermore, the $HV(x)$ profiles of the samples annealed at 800°C allow for the estimation of the extent of the plastic deformation localization zone ($x_1$) formed during the impact against the steel target. As seen in Fig. 14, following testing at an initial impact velocity of 120 m/s, the localized deformation zone does not exceed $x_1$ = 1–2 mm (Fig. 14a). Increasing the initial impact velocity to 165 m/s extends the deformed zone to $x_1$ ~ 6 mm (Fig. 14b). For the sample tested at 245 m/s, plastic deformation localization zone exceeds 11 mm in length (Fig. 14c).

The non-monotonic microhardness profile of the recrystallized samples (Fig. 14) correlates with the microstructural evolution in Zone *D*. As an example, Fig. 15 presents micrographs of Zone *D* for samples subjected to impact velocities of 120 and 245 m/s, followed by annealing at 600, 700, and 800°C. As can be seen in Fig. 15, the microstructure of the steel in Zone *D* changes non-monotonically with increasing annealing temperature; in particular, the deformed steel annealed at 800°C has a smaller grain size than that annealed at 700°C. This suggests that the non-monotonic variation in $HV(x)$ shown in Fig. 14 is caused by non-monotonic changes in grain size and in the volume fraction of the recrystallized microstructure with increasing distance from the impact zone.

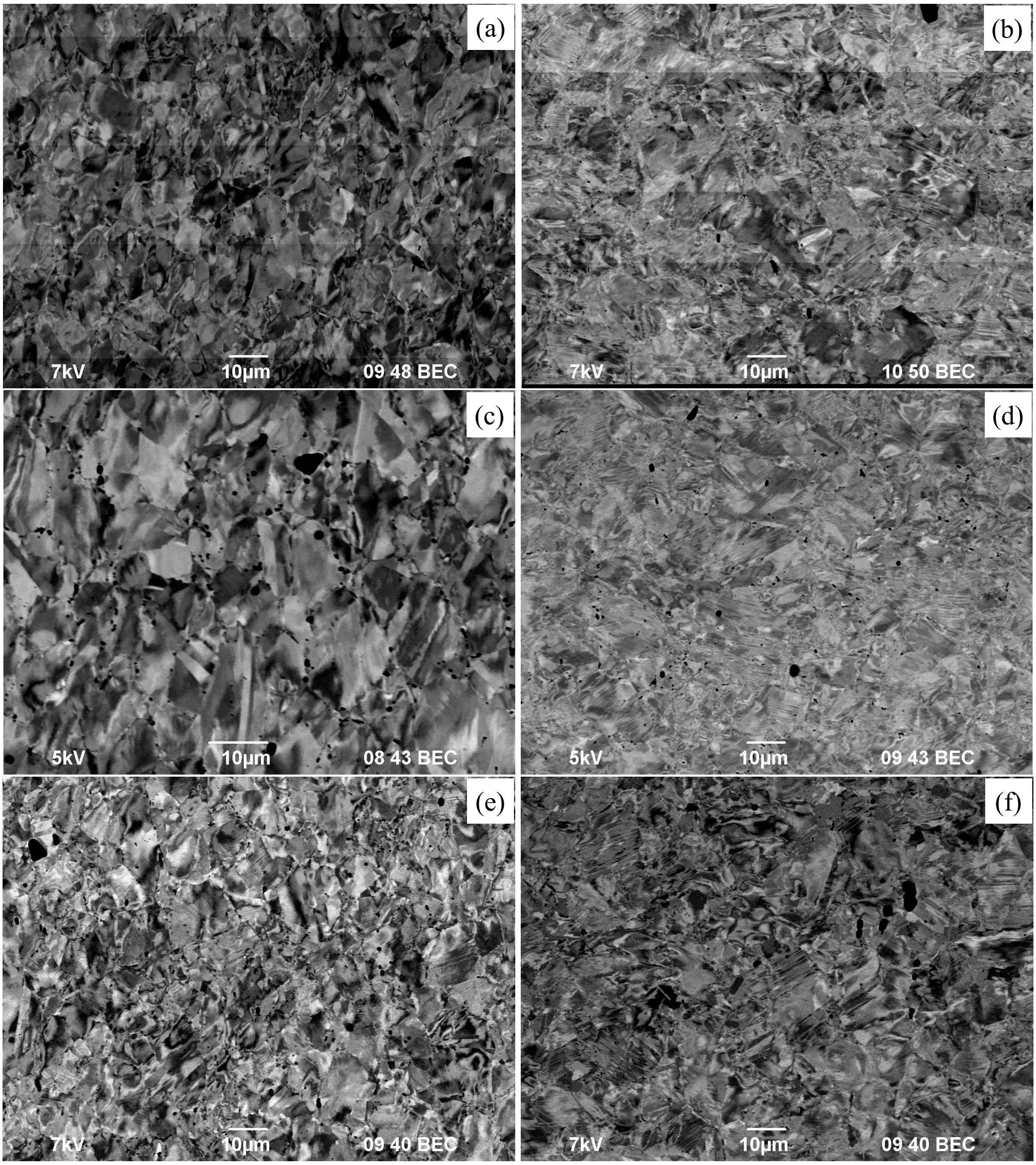

**Fig. 15.** Effect of annealing temperature on the microstructure of Zone *D* for samples subjected to impact velocities of 120 m/s (a, c, e) and 245 m/s (b, d, f). Annealing temperatures: (a, b) 600°C; (c, d) 700°C; (e, f) and 800°C. SEM

It is noteworthy that electrochemical polishing causes localized corrosion fracture of austenite grain boundaries. As can be seen in Figs. 15c and 16, submicron regions of enhanced etchability[1] form at the boundaries of recrystallized grains. Since the annealing temperature exceeds the temperature at which the reverse transformation of martensite to austenite is completed [21, 24], these regions of enhanced etchability cannot be associated with martensite. In highly deformed regions of the microstructure, such localized defects at grain boundaries are practically not detected (see, for example, Fig. 15d). We note the work [87, 92-94] in which the possibility of micropore formation at migrating grain boundaries was theoretically predicted. The large faceted defects observed in Fig. 16 are evidently associated with the fracture of TiC inclusions present in the microstructure of the coarse-grained steel (Fig. 3).

[1] Only isolated micron- and submicron-sized pores are present on the sample surface after mechanical polishing. In our opinion, this is because plastic deformation occurs in the surface layer during mechanical polishing. Active viscous flow of the surface layer leads to the disappearance of fine micron- and submicron-sized pores.

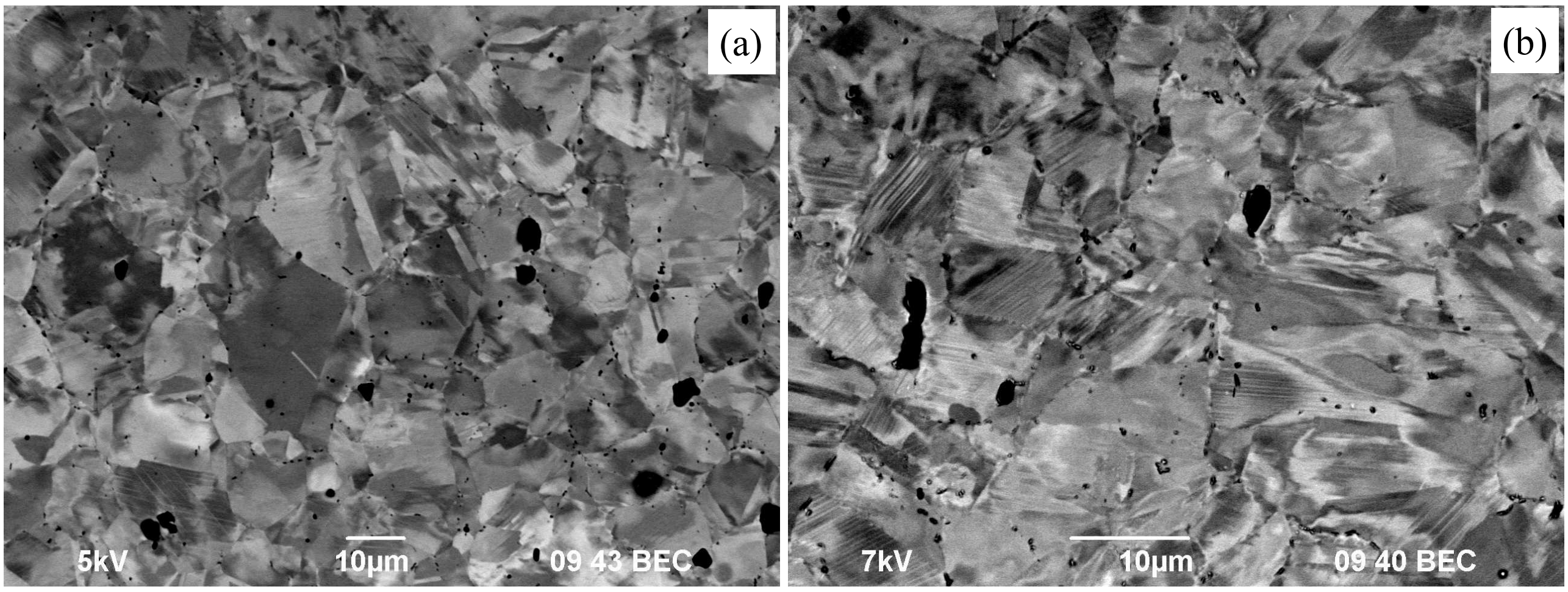

**Fig. 16.** SEM micrographs of the microstructure of Zone *D* in samples annealed at 700°C (a) and 800°C (b). Impact velocity: 235 m/s. Some regions where fine defects formed are outlined by dashed lines. Arrows indicate large defects formed as a result of TiC inclusion fracture

## 4. Discussion

First, the main findings are summarized, with a focus on the most unexpected results that require further detailed analysis:

1. Finite element modeling (FEM) results indicate that during testing, the local plastic strain in the impact zone reaches 15 and 70% at 120 and 245 m/s, respectively (Appendix A). This exceeds the critical strain required for the onset of strain-induced martensite formation in this steel [21]. However, EBSD results revealed no martensite formation up to 245 m/s. Furthermore, FEM results (Appendix A) indicate that significant heating does not occur at this velocity, and the temperature in the impact zone does not exceed 200°C.

2. Taylor impact testing is accompanied by an increase in the microhardness of austenitic steel more than twofold (from 1800 to 3800 MPa) without significant grain refinement or martensite formation. This indicates that the primary contribution to strain hardening under these conditions come from dislocation strengthening and, as evidenced by microstructural analysis, deformation twinning.

3. As a first approximation, the microhardness profile along the central axis of the sample can be accurately interpolated by a linear function (Fig. 7). However, for tests at high impact velocities (230 and 245 m/s), a decrease in microhardness below this linear trend is observed at a distance of ~1.5–2.5 mm from the impact plane. The $HV(x)$ profiles for the samples tested at 120 and 165 m/s remain closer to linear. This indirectly suggests that deformation at high rates is highly non-uniform, and the $HV(x)$ profile can serve as a tool for studying the heterogeneous plastic flow of austenitic steel under Taylor impact conditions. One of the primary reasons for the non-monotonic $HV(x)$ profile is the occurrence of dynamic recrystallization.

4. Recrystallization annealing leads to a change in the shape of the $HV(x)$ profile. As shown in Fig. 10, a distinct maximum appears in the $HV(x)$ profile, the position of which ($x_1$) depends on the impact velocity. Increasing the impact velocity from 120 to 245 mm/s leads to an increase in $x_1$ from 1–2 mm to ~11 mm. Notably, in the most heavily deformed zone, recrystallization annealing induces pronounced softening, reducing the microhardness to 2050–2400 MPa.

One of the most unexpected findings, which requires special discussion, is the formation of a very small amount of martensite at high impact velocity. As previously mentioned, both experimental and modeling results demonstrate that during Taylor impact testing at 245 m/s, the strain in the impact zone reaches 70%. At the same time, the fraction of martensite remains low, not exceeding 5%. The local heating of the metal in the impact zone reaches 200°C, and the strain rate approaches $10^4$–$10^5$ $s^{-1}$ (Appendix A).

In studies [20, 21], it was shown that martensite formation in metastable austenitic steels such as 321 and its closest counterparts (AISI 304, AISI 321) begins at a strain level of 5–10% at room temperature. When a steel rod is deformed by rotary swaging or tensile testing to a strain of ~70%, the martensite volume fraction reaches ~20–25% [24-26, 79]. It is well established that under compressive loading, the fraction of martensite is approximately half of that observed under tensile loading [21, 66, 88]. In addition, it should be noted that even a slight increase in the deformation temperature leads to a significant reduction in the martensite content in austenitic steel [20, 95, 96]. As mentioned in the Introduction, an increase in the strain rate also leads to a decrease in the martensite content. For instance, it was demonstrated in [20] that as the strain rate of 301LN steel increases from $3 \cdot 10^{-4}$ to 200 $s^{-1}$, the martensite content decreases from 80 to 30% (at a true strain of $e = 0.3$). Therefore, in our view, the low martensite content in the deformed steel 321 is due to the combined effect of three factors: (i) the compressive test configuration; (ii) heating of the sample during deformation; and (iii) high strain rates. In our opinion, the combination of these factors also accounts for the low martensite content observed in fine-grained rods of metastable steel 321 after RS without forced cooling [23].

**Appendix A.** Results of finite element modeling of the deformation behavior of steel 321 samples during Taylor impact testing

The target was discretized into 87 948 tetrahedral finite elements, while the sample was represented as a set of 488 072 SPH particles with a size of $d_{\mathrm{sph}}$ = 0.1 mm. The geometric model of the system is illustrated in Fig. A1. The target was modeled as a cylinder ($h$ = 60 mm, $R$ = 35 mm), and the initial dimensions of the numerical sample matched those of the experimental samples (height $h_0$ = 24.75 ± 0.25 mm, diameter $d$ = 5 ± 0.1 mm). The parameters for the Johnson-Cook constitutive model were determined by comparing the final deformed geometry of the sample after the Taylor impact test with the results of the numerical finite element simulation [51].

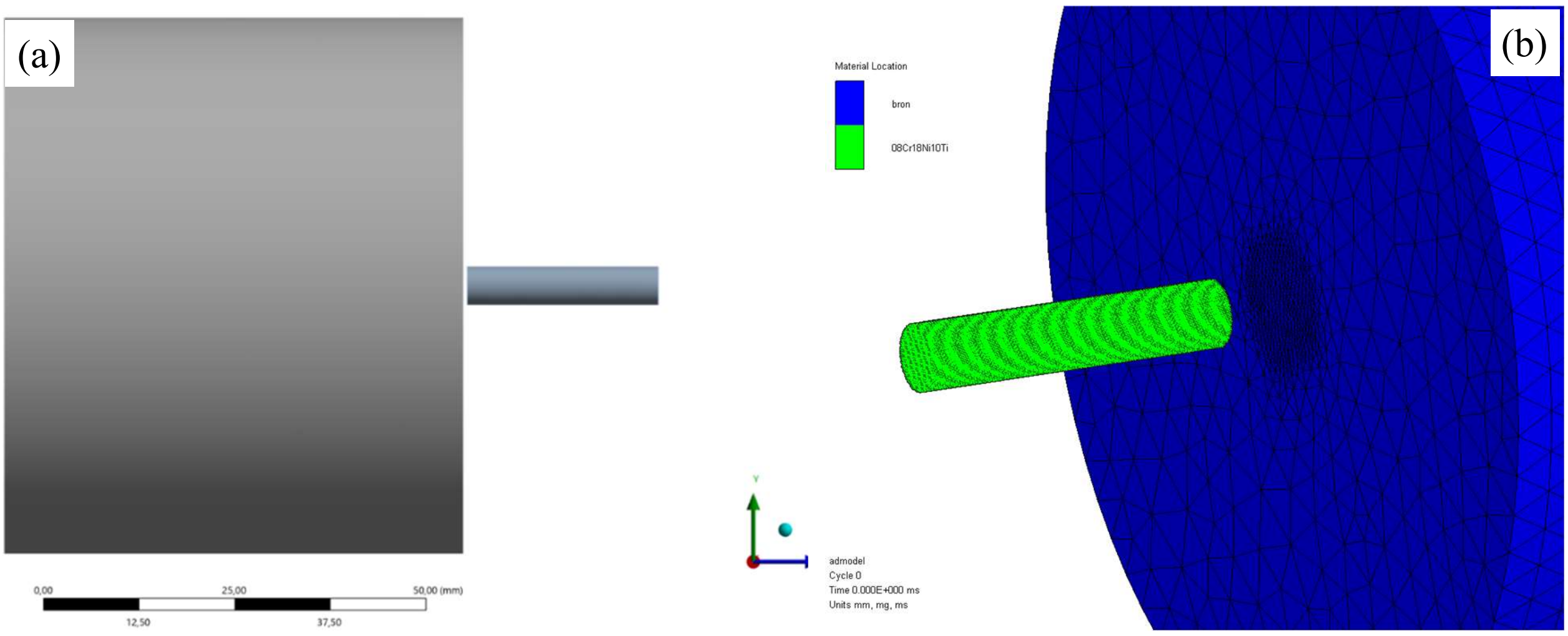

**Fig. A1** Geometric model of the sample–target system, illustrating the finite element mesh and the system of the SPH particles

The strain distribution in the cylindrical steel sample was modeled using the finite element method in the ANSYS Workbench software package. For this analysis, the Johnson-Cook plasticity and damage models [97] were used, which account for the dependence of the flow stress (FS) on the strain rate and the material temperature ($T$) during testing:

$$FS = \left(A + B\varepsilon_p^n\right)\left(1 + Cln(\dot{\varepsilon}_p{}^n/\dot{\varepsilon}_0)\right)\left(1 - [(T - RT)/(T_m - RT)]^m\right), \tag{A1}$$

where $\varepsilon_{\mathrm{p}}$ is the plastic strain intensity, $\dot{\varepsilon}_{\mathrm{p}}$ is the plastic strain rate intensity, $T_m$ is the melting temperature, $RT$ is the room temperature, and $A$, $B$, $C$, $n$, $m$, and $\dot{\varepsilon}_0$ are the numerical coefficients of the model;

$$\varepsilon_f = \left(D_1 + D_2 exp(D_3\sigma^*)\right)\left(1 + D_4 \, ln \, \dot{\varepsilon}_p\right)\left(1 + D_5(T - RT)/(T_m - RT)\right), \tag{A2}$$

where $\sigma^*$ is stress triaxiality (the ratio of hydrostatic stress (mean stress) to von Mises equivalent stress), and $D_1$, $D_2$, $D_3$, $D_4$, and $D_5$ are the numerical coefficients of the model.

Equation (A1) describes the strain hardening process of the material and includes the following constants, which are determined by comparing the simulated geometry of the sample with the experimental dimensions of samples tested at various impact velocities: $A$ – quasi-static yield strength, $B$ – strain hardening modulus, $n$ – strain hardening exponent, $C$ – strain rate sensitivity coefficient, and $m$ – thermal softening exponent.

Equation (A2) describes the damage evolution (fracture) and includes the following parameters: $D_1$ – initial failure strain, $D_2$ – exponential growth coefficient for failure strain, $D_3$ – stress triaxiality coefficient, $D_4$ – strain rate sensitivity coefficient for damage, and $D_5$ – temperature sensitivity coefficient for damage.

The simulation results indicate that under high-strain-rate impact, shear bands form in the impact zone, whereas at lower impact velocities, a relatively uniform distribution of residual strains is observed in the material volume (Fig. A2). The magnitude of local plastic strain in the impact zone against the steel target reaches 15 and 70% at 120 and 245 m/s, respectively. The color scales in Fig. A2b and Fig. A2d are normalized independently; therefore, the same color corresponds to different strain magnitudes in each plot, which is a default visualization feature in ANSYS Workbench. Notably, the simulated distribution patterns of residual strains in the samples tested at 120 m/s and 245 m/s show good qualitative agreement with the experimental microhardness distribution profiles presented in Fig. 7 of the main text.

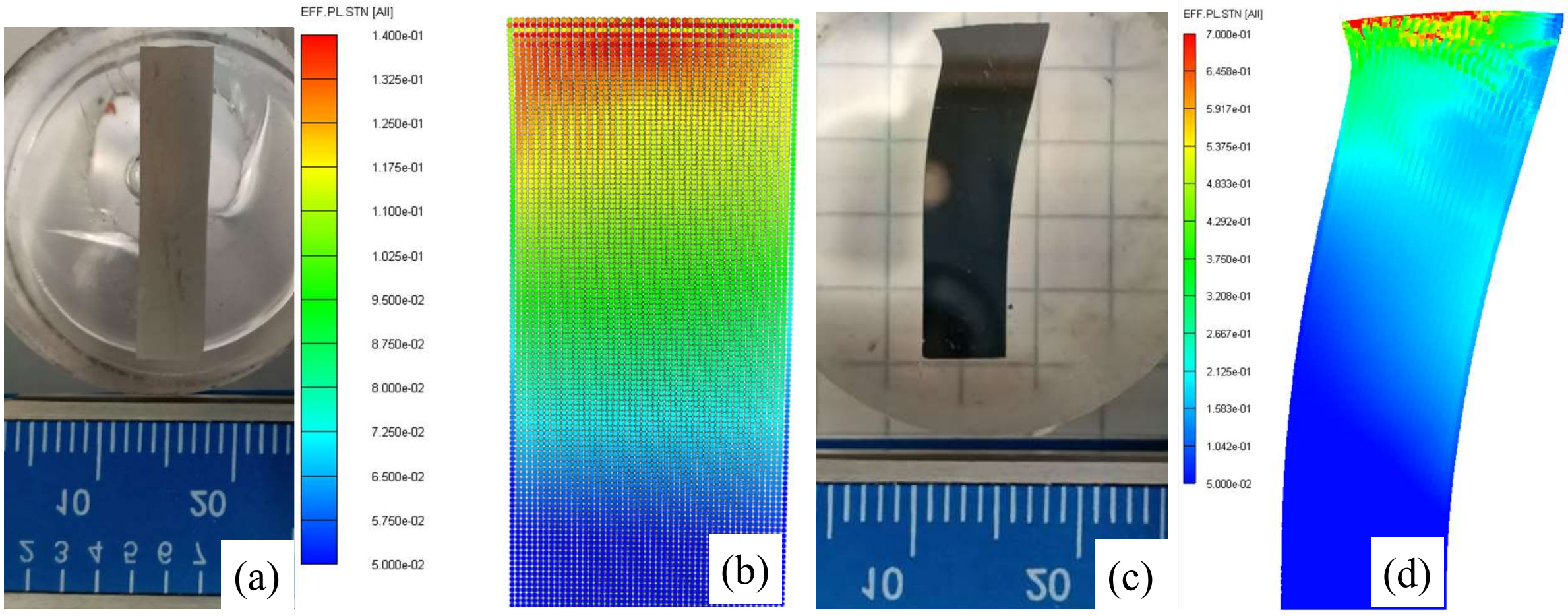

**Fig. A2** Overall views of the deformed samples (a, c) and the corresponding FEM simulation results (b, d) showing the residual strain distribution after impact testing at 120 m/s (a, b) and 245 m/s (c, d)

It should be noted that the calculated dependence of the yield strength ($YS$) on the distance from the impact plane of the sample also exhibits a linear trend (Fig. A3) and qualitatively corresponds to the experimental dependence $HV(x)$ presented in Fig. 5. The coefficient of determination ($R^2$) for the calculated dependences $YS(x)$ varies from 0.88 (at 245 m/s) to 0.98 (at 120 m/s). Consistent with the experimental dependences $HV(x)$, an increase in the impact velocity leads to a slight decrease in the $R^2$ value. The reduced accuracy of the agreement between the calculations and experimental data is associated with the non-monotonic variation in the $HV(x)$ profile caused by intensive dynamic recrystallization at high strain rates.

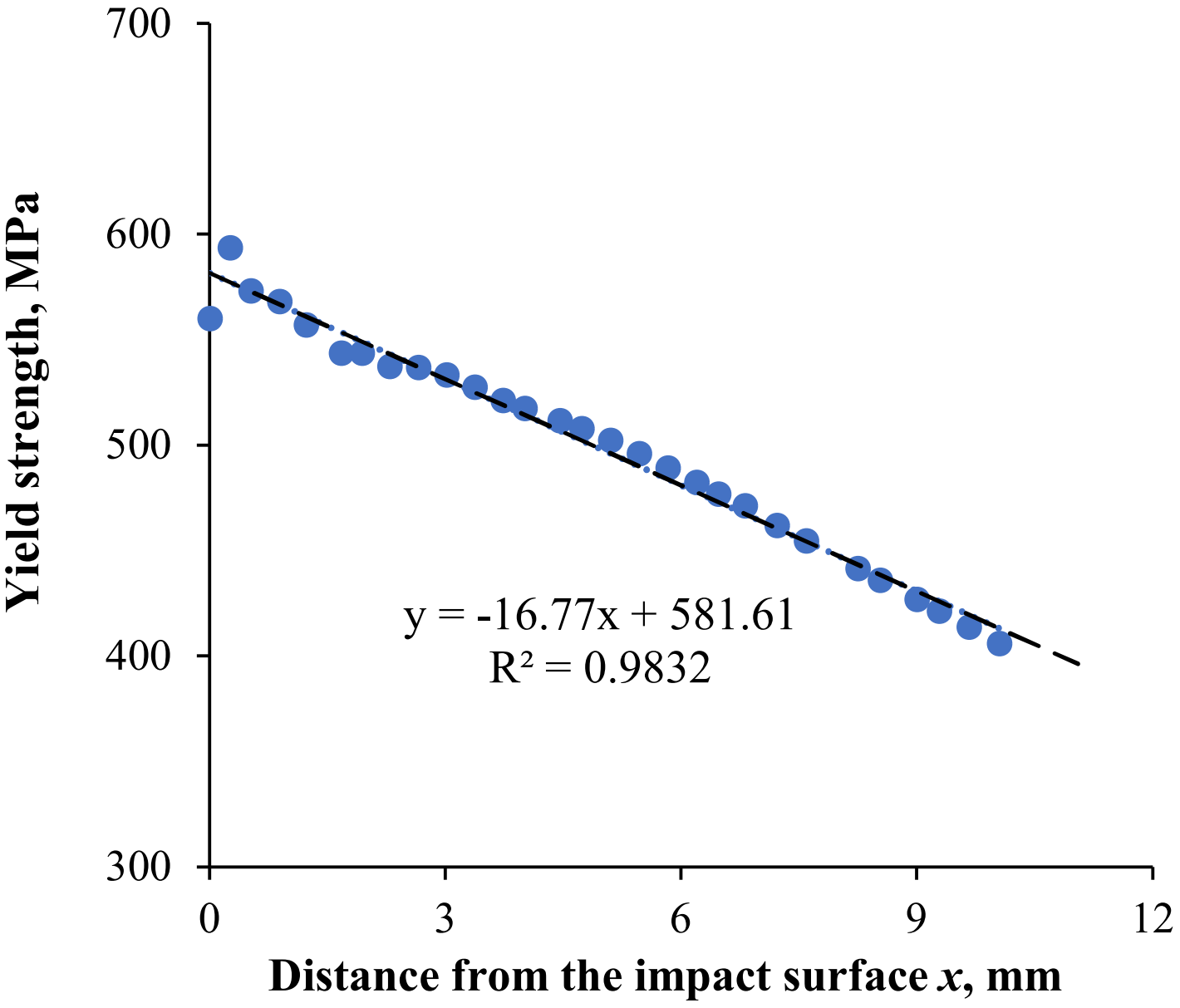

**Fig. A3** Calculated YS profile as a function of distance from the impact plane at 120 m/s. Analysis of the calculated residual strain distribution presented in Fig. A2b

Fig. A4 presents the strain rate distribution at various times following the impact of the samples against the target at 120 and 245 m/s. As seen in the Fig. A4, as time progresses after impact, a typical plastic wave propagates from the impact plane into the sample volume, accompanied by a simultaneous decrease in the strain rate. At the initial moment of impact at 120 m/s, the strain rate in the impact zone reaches $4 \cdot 10^4$ $s^{-1}$, while at 245 m/s, the strain rate reaches $2 \cdot 10^5$ $s^{-1}$.

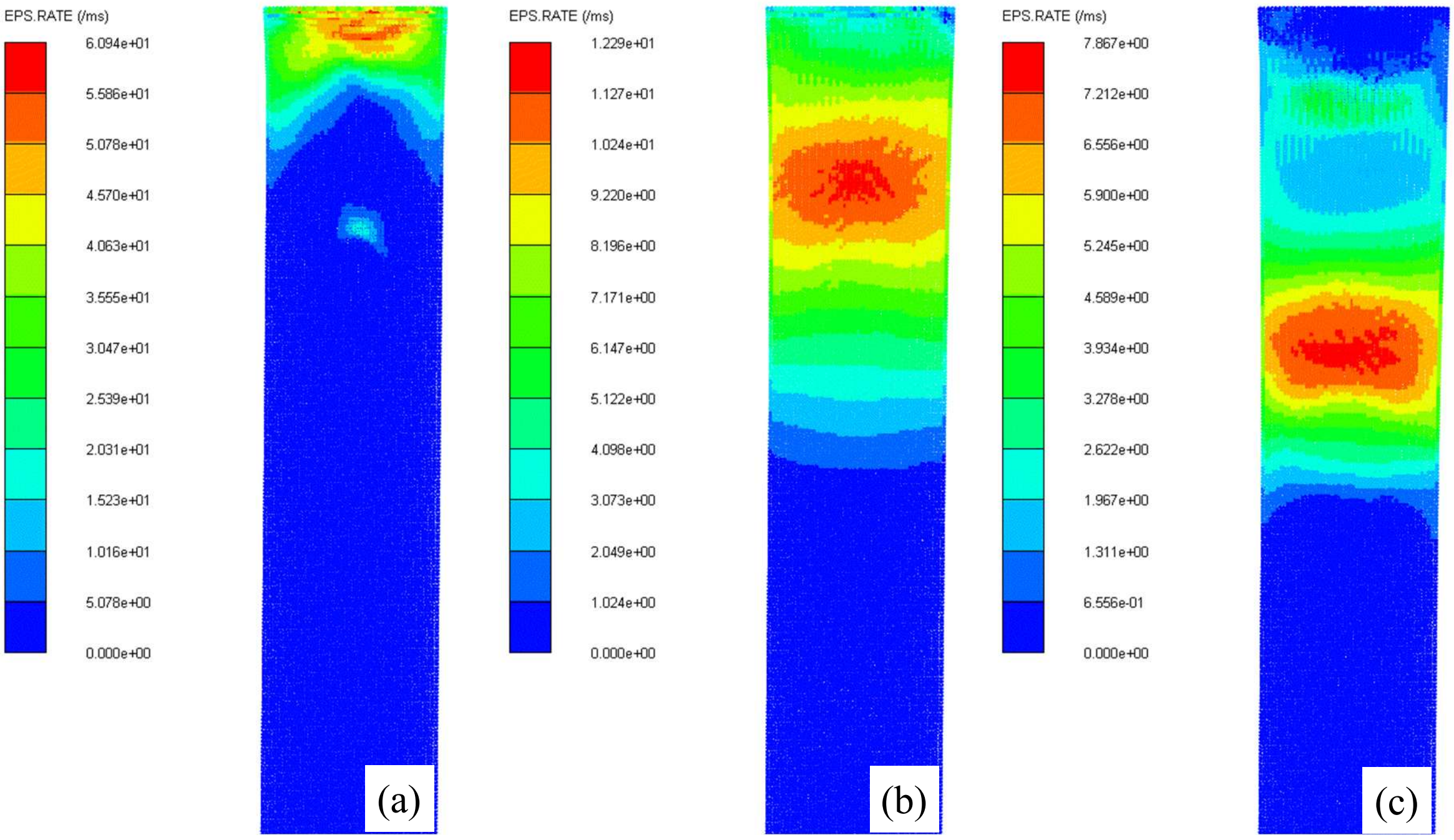

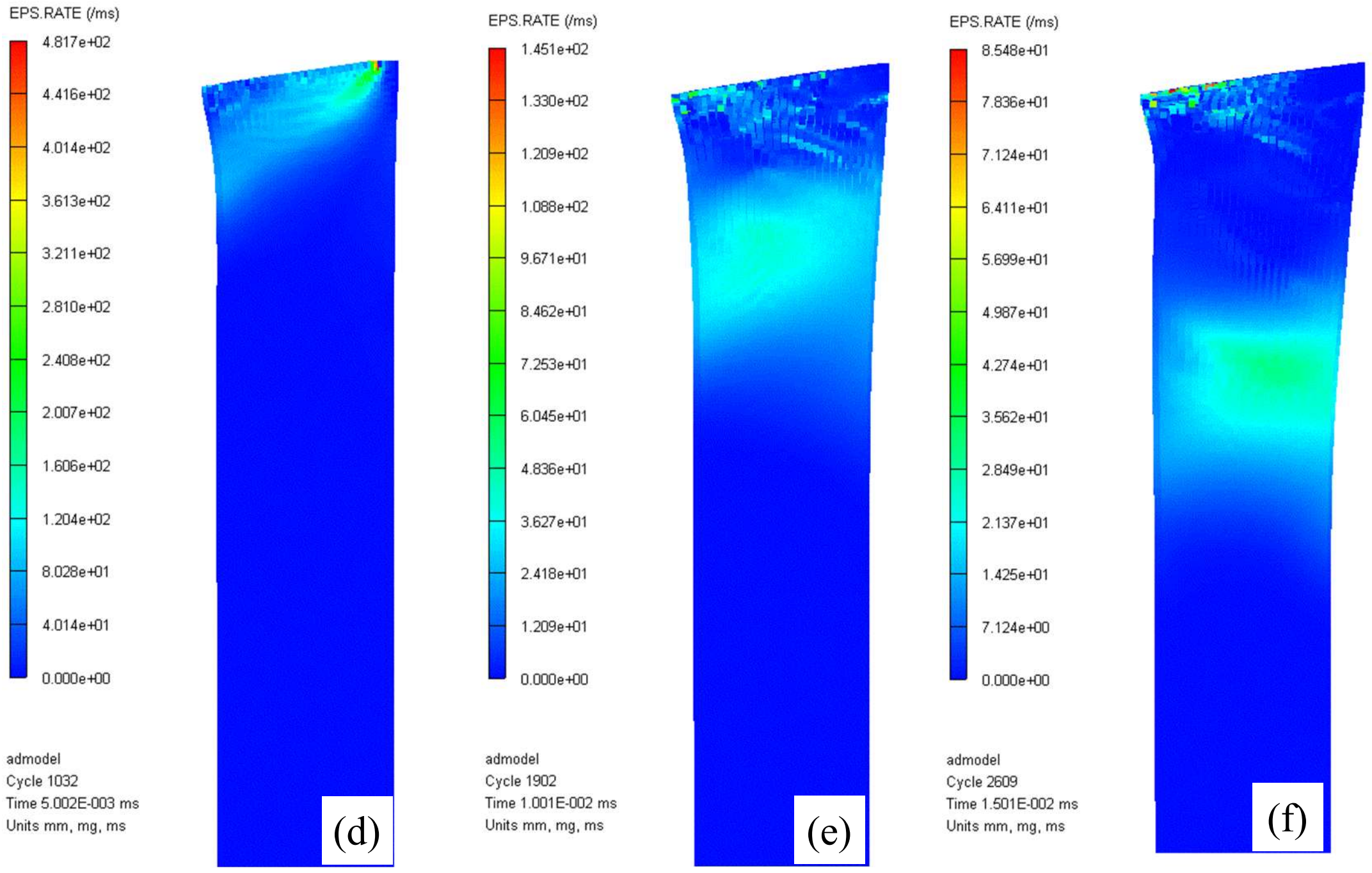

**Fig. A4** Formation and propagation of a plastic wave in the sample volume during impact testing at 120 m/s (a, b, c) and 245 m/s (d, e, f). The color scale represents the strain rate distribution at various time steps

To determine the parameters of the Johnson-Cook constitutive model (Equation (A1)) for steel 321, the geometric parameters of the model object and the steel sample were compared after impact with the flat target (Fig. A2). Over 300 combinations of material constants were tested during this process. Table A1 presents the values of the Johnson-Cook constitutive model constants, determined based on the results of finite element modeling.

**Table A1.** Johnson-Cook constitutive model parameters for steel 321

| JC Strength | | | JC Failure | |
| --- | --- | --- | --- | --- |
| Constant | Value | | Constant | Value |
| | This work | Ref. [91] | | |
| $C$ | 0.2 | $8.18 \cdot 10^{-3}$ | $D_1$ | 0.55 |
| $m$ | 1.0 | 1.18 | $D_2$ | 0.34 |
| $A$, MPa | 300 | 248.8 | $D_3$ | -2.4 |
| $B$, MPa | 1700 | 1339 | $D_4$ | 0.01 |
| $n$ | 0.88 | 0.6939 | $D_5$ | 1.61 |

The differences between the constants of Eq. (A1) and previously published data [98] are due to differences in the test scheme and experimental conditions. It is also important to consider that, during high-rate Taylor impact testing, shear bands form and dynamic recrystallization begins; both processes significantly affect the deformation behavior of the material. In [98], the parameters of the JC equation were fitted by analyzing the results of dynamic tests performed using the split Hopkinson pressure bar (Kolsky bar) technique. The compressive curves were used to determine the ultimate strength and its dependence on the strain rate and deformation temperature. In [98], the constants were fitted using the LS-DYNA software package under the assumptions that the problem was homogeneous and one-dimensional, a uniaxial stress state was realized, and the ultimate strength of the steel corresponded to the flow stress in Eq. (A1). Information on the microstructure and mechanical properties of steel 321 was not provided in [98]. The authors of [98] additionally determined the parameters of Eq. (A1) assuming that, according to the models [99–101], the dependence of flow stress on strain rate can have a more complex form. They showed that, using the model [101] ($FS(\dot{\varepsilon}) \sim 1 + (\dot{\varepsilon}_p/C)^{1/p}$), good agreement (within 9%) could be achieved between the calculation results and the dynamic compression curves, as well as the results of high-rate indentation experiments with spherical and conical indenters and dynamic loading experiments performed using the Brazilian test.

It should be noted that the deformation process of the samples is accompanied by an increase in their temperature, which, in turn, can affect the content of martensite [21]. In the numerical simulations, a specific heat capacity at constant pressure, $C_p$, of 472 J/(kg·K) was used. The results of the numerical calculations are presented in Fig. A5. As shown in the Fig. A5, upon impact against the target at 120 m/s, the temperature in the impact zone reaches 70°C, whereas at an impact velocity of 245 m/s, it rises to ~200°C. The observed temperature rise may have a significant effect on the intensity of martensite formation in metastable austenitic steels [20, 21, 66, 95]. It is likely that the presence of martensite in samples tested at high strain rates and subjected to significant heating during testing is associated with the triaxial stress–strain state. According to [46], the development of a multiaxial stress–strain state during testing leads to an increase in the martensite content.

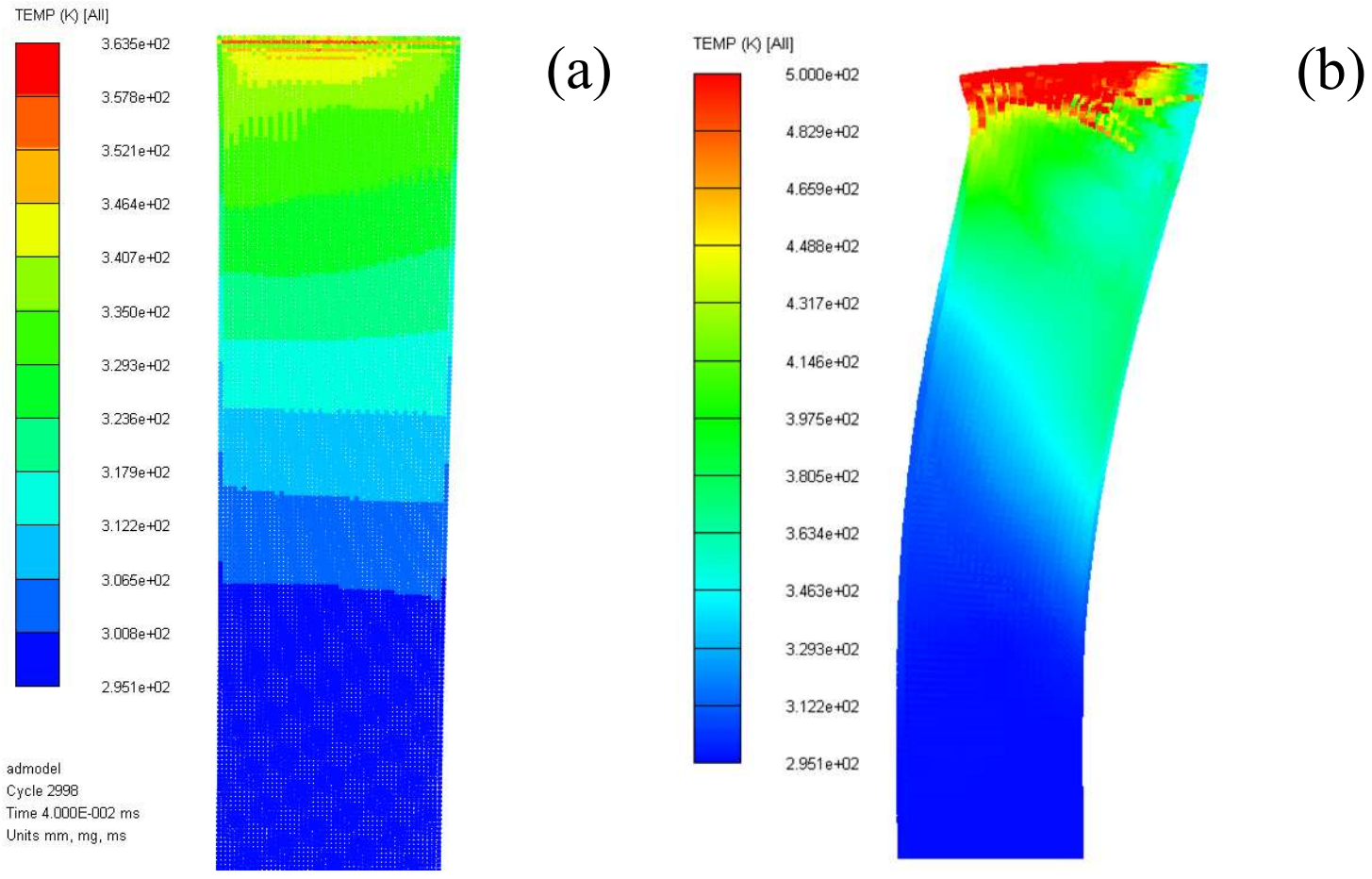

**Fig. A5** Calculated temperature distributions (in K) in the impact zone between the samples and the target. Impact velocities of 120 m/s (a) and 245 m/s (b)

## 5. Conclusions

1. The primary mechanisms of high plastic strain-rate in austenitic steel 321 during Taylor impact testing are dislocation slip, which leads to an increase in microhardness due to dislocation strengthening, and deformation twinning. The microhardness of the heavily deformed steel near the impact zone reaches 3600 MPa and 3780–3800 MPa at 120 and 245 m/s, respectively. The high-rate impact of the sample against the target does not result in significant austenite grain refinement. The formation of strain-induced martensite in the samples tested at high impact velocities is primarily attributed to the development of a complex triaxial stress state within the impact zone.

2. Annealing at temperatures above 700°C initiates recrystallization in the deformed regions of the samples. The microhardness profile along the longitudinal axis of the recrystallized samples exhibits a distinct maximum. As the impact velocity increases from 120 m/s to 245 m/s, the distance from the impact plane to the maximum microhardness increases from 1–2 mm to ~11 mm.

**Funding:** The work was supported by the Ministry of Science and Higher Education of the Russian Federation (grants #FSWR-2026-0039, FSWR-2026-0010).

**Author contributions**: **N.V. Melekhin**: Supervision, Project administration, Formal Analysis, Writing–Original Draft, Recourses, Funding acquisition; **A.M. Bragov** & **V.V. Balandin**: Investigation (Taylor test); **A.V. Nokhrin**: Methodology, Writing–Original Draft, Writing–Review & Editing, Data curation, Visualization; **D.A. Zotov**: Investigation (Microhardness, SEM, OM); **K.A. Rubtsova**: Investigation (XRD); **N.N. Berendeev** & **D.D. Kulagin**: Formal Analysis, Investigation (FEM, Appendix A).

**Acknowledgments:** The authors thank N.V. Sakharov for the results of microstructure studies using the EBSD method and P.V. Andreev for assistance in analyzing the results of X-ray studies.

**Declaration of competing interest**: The authors declare that they have no known competing financial interests or personal relationships that could have appeared to influence the work reported in this paper.

**Data availability:** Data will be made available on request.

## References

1. Z.Q. Wang, I.J. Beyerlein, R. Lesar, Dislocation motion in high train-rate deformation, Philosophical Magazine 87 (2007) 2263-2279. https://doi.org/10.1080/14786430601153422
2. G.I. Kanel, S.I. Ashitkov, V.E. Fortov, et al., Unusual plasticity and strength of metals at ultra-short load durations, Physics-Uspekhi, 60 (2017) 490-508. https://doi.org/10.3367/UFNe.2016.12.038004

3. N.V. Melekhin, A.M. Bragov, N.N. Berendeev, et al., Microcumulation at impact loading as a method of comparative evaluation of dynamic plasticity of metallic materials: Case of copper, Int. J. Impact Eng. 174 (2023) 104481. https://doi.org/10.1016/j.ijimpeng.2022.104481
4. B. Gurrutxaga-Lerma, J. Verschueren, et al., The mechanics and physics of high-speed dislocations: a critical review, Int. Mater. Rev. 66 (2020) 215-255. https://doi.org/10.1080/09506608.2020.1749781
5. Q. Liu, L. Fang, Z. Xiong, et al., The response of dislocations, low angle grain boundaries and high angle grain boundaries at high strain rates, Mater. Sci. Eng. A 822 (2021) 141704. https://doi.org/10.1016/j.msea.2021.141704
6. H. Fan, Q. Wang, J.A. El-Awady, et al., Strain rate dependency of dislocation plasticity, Nature Comm. 12 (2021) https://doi.org/10.1038/s41467-021-21939-1
7. N. Yan, Z. Li, M.A. Meyers, Shear localization in metallic materials at high strain rates, Progr. Mater. Sci. 119 (2021) 100755. https://doi.org/10.1016/j.pmatsci.2020.100755
8. F.C. Salvado, F. Teixeira-Dias, S.M. Walley, et al., A review on the strain rate dependency of the dynamic viscoplastic response of FCC metals, Progr. Mater. Sci. 88 (2017) 186-231. https://doi.org/10.1016/j.pmatsci.2017.04.004
9. A.M. Bragov, A.Y. Konstantinov, A.K. Lomunov, et al., Mechanical and structural aspects of high-strain-rate deformation of NiTi alloy, Phys. Met. Metallogr. 116 (2015) 385-392. https://doi.org/10.1134/S0031918X15040031
10. R.W. Armstrong, S.M. Walley, High strain rate properties of metals and alloys, Int. Mater. Rev. 53 (2013) 105-128. https://doi.org/10.1179/174328008X277795
11. G.I. Kanel, S.V. Razorenov, G.V. Garkushin, et al., Change of the kinetics of shock-wave deformation and fracture of VT1-0 titanium as a result of annealing, Phys. Solid State 58 (2016) 1191-1198. https://doi.org/10.1134/S1063783416060202
12. G.V. Garkushin, S.V. Razorenov, A.S. Savinykh, G.I. Kanel, Anomaly in the dynamic strength of austenitic stainless steel 12Cr19Ni10Ti under shock wave loading, Mechanics of Solids 52 (2017) 407-416. https://doi.org/10.3103/S0025654417040070
13. S.V. Razorenov, G.V. Garkushin, G.I. Kanel’, et al., Behavior of the nickel-titanium alloys with the shape memory effect under conditions of shock wave loading, Phys. Solid State 53 (2011) 824-829. https://doi.org/10.1134/S1063783411040305
14. G.I. Kanel, S.V. Razorenov, E.B. Zaretsky, et al., Thermal “softening” and “hardening” of titanium and its alloy at high strain rates of shock-wave deforming, Phys. Solid State 45 (2003) 656-661. https://doi.org/10.1134/1.1569001

15. S.V. Razorenov, A.S. Savinykh, E.B. Zaretsky, et al., Effect of preliminary strain hardening on the flow stress of titanium and a titanium alloy during shock compression, Phys. Solid State, 47 (2005) 663-669. https://doi.org/10.1134/1.1913977
16. G.V. Garkushin, S.V. Razorenov, O.N. Ignatova, et al., Submicrosecond strength of ultrafine-grained materials, Mech. Solids 45 (2010) 624-632. https://doi.org/10.3103/S0025654410040114
17. D.J. Savage, B.A. McWilliams, S.C. Vogel, et al., Mechanical behavior and texture evolution of WE43 magnesium-rare earth alloy in Split-Hopkinson Pressure Bar and Taylor Impact Cylinder Testing, Int. J. Impact Eng. 143 (2020) 103589. https://doi.org/10.1016/j.ijimpeng.2020.103589
18. L.X. Chen, J. Xu, T. Yang, et al., Microstructure evolution of metastable dual-phase high-entropy alloy $Fe_{50}Mn_{30}Co_{10}Cr_{10}$ under Taylor impact tests: Experiments and constitutive modeling, Intermetallics 191 (2026) 109194. https://doi.org/10.1016/j.intermet.2026.109194
19. X. Xu, L. Wang, S.H. Guo, et al., Split Hopkinson pressure bar and Taylor impact responses of dual-phase high-entropy alloy $Al_{0.3}CoCrFeNiTi_{0.3}$: Experiments and constitutive modeling, J. Alloys Compd. 1040 (2025) 183544. https://doi.org/10.1016/j.jallcom.2025.183544
20. A. Järvenpää, M. Jaskari, A. Kisko, P. Karjalainen, Processing and properties of reversion-treated austenitic stainless steels, Metals 10 (2020) 281. https://doi.org/10.3390/met10020281
21. M.J. Sohrabi, M. Naghizadeh, H. Mirzadeh, Deformation-induced martensite in austenitic stainless steels: A review, Archiv. Civ. Mech. Eng. 20 (2020) 124. https://doi.org/10.1007/s43452-020-00130-1
22. A.A. Tiamiyu, U. Eduok, J.A. Szpunar, A.G. Odeshi, Corrosion behavior of metastable AISI 321 austenitic stainless steel: Investigating the effect of grain size and prior plastic deformation on its degradation pattern insaline media, Sci. Rep. 9 (2019) 12116. https://doi.org/10.1038/s41598-019-48594-3
23. D.A. Zotov, V.I. Kopylov, M.K. Chegurov, et al., Study of mechanical properties and corrosion resistance of ultrafine-grained austenitic chromium-nickel steel produced by Rotary Swaging, Phys. Met. Metallogr., 126 (2025) 482-495. (in Russian). https://doi.org/10.31857/S0015323025040091
24. D. Panov, E. Kudryavtsev, R. Chernichenko, et al., Mechanisms of the reverse martensite-to-austenite transformation in a metastable austenitic stainless steel, Metals 11 (2021) 599. https://doi.org/10.3390/met11040599
25. D.O. Panov, E.A. Kudryavtsev, R.S. Chernichenko, et al., Significantly enhanced mechanical properties of metastable austenitic stainless steel with large-scale gradient structure, Mater. Sci. Eng. A 927 (2025) 147975. https://doi.org/10.1016/j.msea.2025.147975
26. D.O. Panov, R.S. Chernichenko, S.V. Naumov, et al., Excellent strength-toughness synergy in metastable austenitic stainless steel due to gradient structure formation, Mater. Lett. 303 (2021) 130585. https://doi.org/10.1016/j.matlet.2021.130585

27. M.A. Meyers, L.E. Murr, (eds.) Shock Waves and High-Strain-Rate Phenomena in Metals, 1981, Plenum Press, New York.
28. M.A. Meyers, Dynamic behavior of materials, John Wiley & Sons Inc., A Wiley-Interscience Publ., 1994, Canada, 688 p.
29. E.S. Rodionov, V.V. Pogorelko, V.G. Lupanov, et al., Modified Taylor impact tests with profiled copper cylinders: Experiment and optimization of dislocation plasticity model, Materials 16 (2023) 5602. https://doi.org/10.3390/ma16165602
30. E.F. Dudarev, A.N. Tabachenko, G.P. Bakach, et al., Deformation behavior and spalling fracture of a heterophase aluminum alloy with ultrafine-grained and coarse-grained structure subjected to a nanosecond relativistic high-current electron beam, Russ. Phys. J. 54 (2011) 713-720. https://doi.org/10.1007/s11182-011-9674-4
31. E.N. Borodin, A.E. Mayer, Influence of structure of grain boundaries and size distribution of grains on the yield strength at quasistatic and dynamical loading, Mater. Res. Exp. 4 (2017) 085040. https://doi.org/10.1088/2053-1591/aa8514
32. E.N. Borodin, A.E. Mayer, Theoretical interpretation of abnormal ultrafine-grained material deformation dynamics, Modeling and Simulation in Materials Science and Engineering 24 (2016) 025013. https://doi.org/10.1088/0965-0393/24/2/025013
33. E.N. Borodin, Y.V. Petrov, A.E. Mayer, A.A. Gruzdkov, Maximum yield strength under quasi-static and high-rate plastic deformation of metals, Phys. Solid State 56 (2014) 2470-2479. https://doi.org/10.1134/S1063783414120051
34. B. Farrokh, A.S. Khan, Grain size, strain rate, and temperature dependence of flow stress in ultra-fine grained and nanocrystalline Cu and Al: Synthesis, experiment, and constitutive modeling, Int. J. Plasticity 25 (2009) 715-732. https://doi.org/10.1016/j.ijplas.2008.08.001
35. R.V. Lukashov, A.A. Gruzdkov, G.A. Volkov, et al., Comparative study of dynamic yield strength of coarse-grained and fine-grained M1 copper alloys based on a new approach to anvil impact testing, Phys. Mesomech. 29 (2026) 1-13. https://doi.org/10.1134/S1029959924601891
36. E.N. Borodin, A.E. Mayers, Yield strength of nanocrystalline materials under high-rate plastic deformation, Phys. Solid State 54 (2012) 808-815. https://doi.org/10.1134/S1063783412040038
37. G.G. Savenkov, M.S. Smakovsky, V.V. Stolyarov, et al., Mechanical properties of ultrafine-grained aluminum bronze at high deformation rates, Met. Sci. Heat Treat. 66 (2025) 775–781. https://doi.org/10.1007/s11041-025-01116-7
38. S. Lu, Q.-M. Hu, B. Johansson, L. Vitos, Stacking fault energies of Mn, Co and Nb alloyed austenitic stainless steels, Acta Mater. 59 (2011) 5728-5734. https://doi.org/10.1016/j.actamat.2011.05.049

39. H. Jafarian, Characteristics of nano/ultrafine-grained austenitic TRIP steel fabricated by accumulative roll bonding and subsequent annealing, Mater. Charact. 114 (2016) 88-96. https://doi.org/10.1016/j.matchar.2016.02.012
40. L. Zhu, H. Ruan, A. Chen, et al., Microstructures-based constitutive analysis for mechanical properties of gradient-nanostructured 304 stainless steels, Acta Mater. 128 (2017) 375-390. https://doi.org/10.1016/j.actamat.2017.02.035
41. T.H. Fang, N.R. Tao, Martensitic transformation dominated tensile plastic deformation of nanograins in a gradient nanostructured 316L stainless steel, Acta Mater. 248 (2023) 118780. https://doi.org/10.1016/j.actamat.2023.118780
42. S. Liu, X. Wan, C. Hu, et al., Probing the impact of grain size distribution on the deformation behavior in fine-grained austenitic stainless steel: A critical analysis of unimodal structure versus bimodal structure, Mater. Sci. Eng. A 897 (2024) 146343. https://doi.org/10.1016/j.msea.2024.146343
43. C. Hu, C. He, X. Zhu, et al., The significant role of bimodal lamellar heterostructure for Lüders deformation and TRIP effect in 18Cr–8Ni austenitic stainless steel, Mater. Sci. Eng. A 887 (2023) 145748. https://doi.org/10.1016/j.msea.2023.145748
44. G.V. Klevtsov, R.Z. Valiev, N.A. Klevtsova, et al., Effect of severe plastic deformation on martensitic transformations in a metastable austenitic steel, Letters on Materials 13 (2023) 397-402. https://doi.org/10.22226/2410-3535-2023-4-397-402
45. R.G. Stringfellow, D.M. Parks, G.B. Olson, A constitutive model for transformation plasticity accompanying strain-induced martensitic transformations in metastable austenitic steels, Acta Metall. Mater. 40 (1992) 1703-1716. https://doi.org/10.1016/0956-7151(92)90114-T
46. A.M. Beese, D. Mohr, Effect of stress triaxiality and Lode angle on the kinetics of strain-induced austenite-to-martensite transformation, Acta Mater. 59 (2011) 2589-2600. https://doi.org/10.1016/j.actamat.2010.12.040
47. H. Kim, J. Lee, F. Barlat, et al., Experiment and modeling to investigate the effect of stress state, strain and temperature on martensitic phase transformation in TRIP-assisted steel, Acta Mater. 97 (2015) 435-444. https://doi.org/10.1016/j.actamat.2015.06.023
48. Y. Yu, Y. Guo, G. Gao, V.P.W. Shim, Influence of stress triaxiality and strain-rate on fracture – a combined experiment-simulation approach employing 316L stainless steel, Int. J. Impact Eng. 208 (2026) 105537. https://doi.org/10.1016/j.ijimpeng.2025.105537
49. K.G. Rakvåg, T. Børvik, O.S. Hopperstad, A numerical study on the deformation and fracture modes of steel projectiles during Taylor bar impact tests, International Journal of Solids and Structures, 51 (2014) 808-821. https://doi.org/10.1016/j.ijsolstr.2013.11.008

50. S. Kolomy, M. Jopek, J. Sedlak, et al., Study of dynamic behaviour via Taylor anvil test and structure observation of M300 maraging steel fabricated by the selective laser melting method, J. Manuf. Proces. 125 (2024) 283-294. https://doi.org/10.1016/j.jmapro.2024.07.057
51. G.S. Nagicheva, A.V. Nokhrin, N.V. Melekhin, et al., Effect of strain aging of carbon steel after dynamic loading, Techn. Phys. 69 (2024) 103-112. https://journals.ioffe.ru/articles/57891
52. K. Kartikeya, K. Ram, M. Garg, N. Bhatnagar, Mechanical behavior of thin high-hardness steel sheets under high-velocity impact, Int. Impact Eng. 218 (2026) 105842. https://doi.org/10.1016/j.ijimpeng.2026.105842
53. S. Yang, J. Zhao, Y. Chen, et al., Dynamic response and failure of multiple steels under high-velocity impact: Experiments and constitutive modeling, Int. J. Impact Eng. 216 (2026) 105789. https://doi.org/10.1016/j.ijimpeng.2026.105789
54. H. Xue, T. Wang, X.-y. Cui, et al., On the ballistic perforation performance of additively manufactured 316 L stainless steel cylindrical projectiles, Int J. Impact Eng. 178 (2023) 104625. https://doi.org/10.1016/j.ijimpeng.2023.104625
55. S. Lee, H. Huh, Shear stress hardening curves of AISI 4130 steel at ultra-high strain rates with Taylor impact tests, Int. J. Impact Eng. 149 (2021) 103789. https://doi.org/10.1016/j.ijimpeng.2020.103789
56. Yu.I. Mescheryakov, A.K. Divakov, N.I. Zhigacheva, Shock-induced structural transitions and dynamic strength of solids, International Journal of Solids and Structures 41 (2004) 2349-2362. https://doi.org/10.1016/j.ijsolstr.2003.11.015
57. D. Zhang, L. Wei, H. Zhang, et al., Tailoring multiscale austenite for synergistic strengthening via gradient TRIP effect in medium-Mn steel, J. Mater. Res. Technol. 43 (2026) 3137-3149. https://doi.org/10.1016/j.jmrt.2026.06.286
58. M. Liu, D. Tao, X. Wu, et al., Effect of strain rate on martensitic transformation behavior of 304 austenitic stainless steel: experimental characterization and constitutive modeling, J. Mater. Res. Techn. 43 (2026) 6639-6653. https://doi.org/10.1016/j.jmrt.2026.07.227
59. X. Wang, H. Wang, W. Yang, et al., Decoupling temperature and strain rate effects on martensite phase transformation in austenitic stainless steel, Construction and Building Materials 537 (2026) 147012. https://doi.org/10.1016/j.ijplas.2013.05.005
60. J. Talonen, H. Hänninen, P. Nenonen, G. Pape, Effect of strain rate on the strain-induced $\gamma \rightarrow \alpha'$-martensite transformation and mechanical properties of austenitic stainless steels, Metall. Mater. Trans. A 36 (2005) 421-432. https://doi.org/10.1007/s11661-005-0313-y
61. S.S. Hecker, M.G. Stout, K.P. Staudhammer, et al., Effects of Strain State and Strain Rate on Deformation-Induced Transformation in 304 Stainless Steel: Part I. Magnetic Measurements and Mechanical Behavior, Metall. Trans. A 13 (1982) 619-626. https://doi.org/10.1007/BF02644427

62. X. Wang, H. Wang, W. Yang, et al., Decoupling temperature and strain rate effects on martensite phase transformation in austenitic stainless steel, Construction and Building Materials 537 (2026) 147012. https://doi.org/10.1016/j.conbuildmat.2026.147012
63. L. Pun, G.S. Soares, S. Bhusare, et al., Microscale strain localizations and strain-induced martensitic phase transformation in austenitic steel 301LN at different strain rates, Metals 13 (2023) 207. https://doi.org/10.3390/met13020207
64. W.P. Li, B.B. He, Y.H. Sun, et al., Revealing the roles of martensitic transformation in affecting the fatigue resistance of austenitic stainless steel with heterogeneous grain size distribution, Scr. Mater. 246 (2024) 116029. https://doi.org/10.1016/j.scriptamat.2024.116029
65. Y. Tian, O.I. Gorbatov, A. Borgenstam, et al., Deformation microstructure and deformation-induced martensite in austenitic Fe-Cr-Ni alloys depending on stacking fault energy, Metall Mater. Trans. A 48 (2017) 1–7. https://doi.org/10.1007/s11661-016-3839-2
66. G.B. Olson, M. Cohen, Kinetics of strain-induced martensitic nucleation, Metall. Trans. A 6 (1975) 791–795. https://doi.org/10.1007/BF02672301
67. L.E. Murr, K.P. Staudhammer, S.S. Hecker, Effects of Strain State and Strain Rate on Deformation-Induced Transformation in 304 Stainless Steel: Part II. Microstructural Study, Metall. Trans. A 13 (1982) 627–635. https://doi.org/10.1007/BF02644428
68. G. Dong, L. Wang, X. Peng, et al., Influence of strength contrast between austenite and martensite on the yield point elongation phenomenon in a metastable austenitic stainless steel, Acta Mater. 321 (2026) 122827. https://doi.org/10.1016/j.actamat.2026.122827
69. B. Sun, Y. Ma, N. Vanderesse, et al., Macroscopic to nanoscopic in situ investigation on yielding mechanisms in ultrafine grained medium Mn steels: Role of the austenite-ferrite interface, Acta Mater. 178 (2019) 10-25. https://doi.org/10.1016/j.actamat.2019.07.043
70. H. Luo, H. Dong, M. Huang, Effect of intercritical annealing on the Lüders strains of medium Mn transformation-induced plasticity steels, Mater. Des. 83 (2015) 42-48. https://doi.org/10.1016/j.matdes.2015.05.085
71. K. Steineder, D. Krizan, R. Schneider, et al., On the microstructural characteristics influencing the yielding behavior of ultra-fine grained medium-Mn steels, Acta Mater. 139 (2017) 39-50. https://doi.org/10.1016/j.actamat.2017.07.056
72. X.G. Wang, L. Wang, M.X. Huang, Kinematic and thermal characteristics of Lüders and Portevin-Le Châtelier bands in a medium Mn transformation-induced plasticity steel, Acta Mater. 124 (2017) 17-29. https://doi.org/10.1016/j.actamat.2016.10.069
73. G. Si, Y. Bai, R. Zheng, et al., Mechanism of huge Lüders-type deformation in ultrafine grained austenitic stainless steel, Scr. Mater. 159 (2019) 28-32. https://doi.org/10.1016/j.scriptamat.2018.09.007

74. W. Mao, S. Gao, W. Gong, et al., Quantitatively evaluating the huge Lüders band deformation in an ultrafine grain stainless steel by combining in situ neutron diffraction and digital image correlation analysis, Scr. Mater. 235 (2023) 115642. https://doi.org/10.1016/j.scriptamat.2023.115642
75. W. Mao, S. Gao, W. Gong, et al., Martensitic transformation-governed Lüders deformation enables large ductility and late-stage strain hardening in ultrafine-grained austenitic stainless steel at low temperatures, Acta Mater. 278 (2024) 120233. https://doi.org/10.1016/j.actamat.2024.120233
76. Z.C. Li, H. Ding, R.D.K. Misra, Z.H. Cai, Deformation behavior in cold-rolled medium-manganese TRIP steel and effect of pre-strain on the Lüders bands, Mater. Sci. Eng. A 679 (2017) 230-239. https://doi.org/10.1016/j.msea.2016.10.042
77. C. Liu, C. Hu, X. Wang, et al., A new perspective on Lüders band formation in medium-Mn steels based on Lüders-strain-rate and dislocation evolution, Mater. Sci. Eng. A 901 (2024) 146553. https://doi.org/10.1016/j.msea.2024.146553
78. Q. Mao, Y. Liu, Y. Zhao, A review on mechanical properties and microstructure of ultrafine grained metals and alloys processed by rotary swaging, J. Alloys Compd. 896 (2022) 163122. https://doi.org/10.1016/j.jallcom.2021.163122
79. D. Panov, E. Kudryavtsev, S. Naumov, et al., Gradient microstructure and texture formation in a metastable austenitic stainless steel during cold rotary swaging, Materials 16 (2023) 1706. https://doi.org/10.3390/ma16041706
80. O. Rybalchenko, V. Torganchuk, G. Rybalchenko, et al., Effect of rotary swaging on microstructure and properties of Cr-Ni-Ti austenitic stainless steel, Metals 13 (2023) 1760. https://doi.org/10.3390/met13101760
81. G.I. Taylor, The use of flat-ended projectiles for determining dynamic yield stress I. Theoretical considerations, Proc. R. Soc. A. 194 (1948) 289-299. https://doi.org/10.1098/rspa.1948.0081
82. S. Sen, B. Banejee, A. Shaw, Taylor impact test revised: Determination of plasticity parameters for metals and high strain rate, Int. J. Solids Struct. 193-194 (2020) 357-374. https://doi.org/10.1016/j.ijsolstr.2020.02.020
83. E.S. Rodionov, A.E. Mayer, V.G. Lupanov, et al., Effect of annealing on the high-strain-rate deformation of copper in Taylor test, Techn. Phys. 70 (2025) 680-696. https://doi.org/10.61011/JTF.2025.04.60008.276-24
84. S. Zhao, M.N. Antonova, A.Yu. Konstantinov, et al., Relaxation-time approach for modeling complex coupled rate-temperature effects on metallic materials under impact loads, Int. J. Impact Eng. 213 (2026) 105687. https://doi.org/10.1016/j.ijimpeng.2026.105687

85. E.S. Rodionov, V.V. Pogorelko, V.G. Lupanov, et al., Dynamic deformation and fracture of brass: Experiments and dislocation-based model, Int. J. Plasticity 183 (2024) 104165. https://doi.org/10.1016/j.ijplas.2024.104165
86. E.N. Borodin, S.A. Atroshenko, A.E. Mayer, Distribution of dislocations and twins in copper and 18Cr-10Ni-Ti steel under shock-wave loading, Tech. Phys. 59 (2014) 1163–1170. https://doi.org/10.1134/S1063784214080076
87. V.P. Pilyugin, L.M. Voronova, M.V. Degtyarev, et al., Structure evolution of pure iron upon low-temperature deformation under high pressure, Phys. Metals Metallogr. 110 (2010) 564-573. https://doi.org/10.1134/S0031918X10120070
88. M.V. Degtyarev, V.P. Pilyugin, T.I. Chashchukhina, L.M. Voronova, Structure of iron deformed at 250ºC by torsion under a pressure, Phys. Metals Metallogr. 120 (2019) 1193-1199. https://doi.org/10.1134/S0031918X19120044
89. T.I. Chashchukhina, L.M. Voronova, M.V. Degtyarev, D.K. Pokryshkina, Deformation and dynamic recrystallization in copper at different deformation rates in Bridgman anvils, Phys. Metals Metallogr. 111 (2011) 304-313. https://doi.org/10.1134/S0031918X11020049
90. T. Sakai, A. Belyakov, R. Kaibyshev, et al., Dynamic and post-dynamic recrystallization under hot, cold and severe plastic deformation, Progr. Mater. Sci. 60 (2014) 130-207. https://doi.org/10.1016/j.pmatsci.2013.09.002
91. G.K. Williamson, W.M. Hall, X-ray line broadening from filed aluminium and wolfram, Acta Metallurgica 1 (1953) 22-31. https://doi.org/10.1016/0001-6160(53)90006-6
92. A.S. Pupynin, S.V. Kirikov, V.N. Perevezentsev, Diffusion nucleation of cavities in grain junctions of submicrocrystalline materials, Problems of Strength and Plasticity 83 (2021) 276-284. (in Russian). https://doi.org/10.32326/1814-9146-2021-83-3-276-284
93. V.N. Perevezentsev, A.S. Pupynin, A.E. Ogorodnikov, The investigation of the evolution of diffusional properties of nonequilibrium grain boundaries during annealing of submicrocrystalline materials, Letters on Materials 9 (2019) 107-112. https://doi.org/10.22226/2410-3535-2019-1-107-112
94. V.N. Perevezentsev, A.S. Pupynin, A.E. Ogorodnikov, Nanopore evolution kinetics during of submicrocrystalline materials, Techn. Phys. 63 (2018) 1492-1496. https://doi.org/10.1134/S1063784218100171
95. T. Angel, Formation of martensite in austenitic stainless steels effects of deformation, Temperature, and Composition, J. Iron Steel. Inst. 177 (1954) 165-174. https://ci.nii.ac.jp/naid/10024273880

96. K. Spencer, M. Véron, K. Yu-Zhang, J.D. Embury, The strain induced martensite transformation in austenitic stainless steels: Part 1 – Influence of temperature and strain history, Mater. Sci. Technol. 25 (2009) 7-17. https://doi.org/10.1179/174328408X293603
97. G.R. Johnson, W.H. Cook, Fracture characteristics of three metals subjected to various strains, strain rates, temperatures and pressures, Eng. Fract. Mech. 21 (1985) 31-48. http://dx.doi.org/10.1016/0013-7944(85)90052-9
98. A.M. Bragov, L.A. Igumnov, A.Y. Konstantinov, et al., Experimental study and mathematical modeling of the behavior of St.3, 20KH13, and 08KH18N10T steels in wide ranges of strain rates and temperatures, J. Appl. Mechan. Techn. Phys. 56 (2015) 977-983. https://doi.org/10.1134/S0021894415060073
99. H. Huh, W.J. Kang, Crash-worthiness assessment of thin-walled structures with the high-strength steel sheet, Intern. J. Vehicle Design. 30 (2002) 1-21. https://doi.org/10.1504/IJVD.2002.002022
100. D.J. Allen, W.K. Rule, S.E. Jones, Optimizing material strength constants numerically extracted from Taylor impact data, Exp. Mech. 137 (1997) 333-338. https://doi.org/10.1007/BF02317427
101. G.R. Cowper, P.S. Symonds, Strain-hardening and strain-rate effects in the impact loading of cantilever beams, Defense Technical Information Center. (1957). https://apps.dtic.mil/dtic/tr/fulltext/u2/144762.pdf https://doi.org/10.21236/AD0144762